\documentclass[a4paper,UKenglish,cleveref]{lipics-v2021}

\title{Symmetry Reduction for Fractional Biclique Partitions of Kronecker Powers} 

\author{Lea Katharina Herrmann}{Saarland University and Max Planck Institute for Informatics, Saarland Informatics Campus, Saarbrücken, Germany}{leaherrman@mpi-inf.mpg.de}{https://orcid.org/0009-0005-0986-351X}{}

\author{Andreas Karrenbauer}{Max Planck Institute for Informatics, Saarland Informatics Campus, Saarbrücken, Germany\and \url{https://www.mpi-inf.mpg.de/departments/algorithms-complexity/people/current-members/andreas-karrenbauer}}{Andreas.Karrenbauer@mpi-inf.mpg.de}{https://orcid.org/0000-0001-6129-3220}{}
\authorrunning{L. Herrmann and A. Karrenbauer} 

\Copyright{Lea Katharina Herrmann and Andreas Karrenbauer} 



\category{} 

\relatedversion{} 

\supplement{}
\newcommand{\repourl}{https://github.com/Katharina003/Asymptotic-Fractional-Biclique-Partition-Number-of-Bipartite-Graphs}
\supplementdetails[
  subcategory={Source Code},
  linktext={https://github.com/Katharina003/\protect\newline Asymptotic-Fractional-Biclique-Partition-Number-of-Bipartite-Graphs}
]{Software}{\repourl} 

\acknowledgements{GPT-5.2, GPT-5.6 Luna and GPT-6 Sol were used when searching for related work, and GPT-5.6 Luna was used as support for writing code. GPT-5.6 Luna, GPT-6 Luna, GPT-6 Sol and Astra were used to give feedback on writing, proofs and code. GPT 6.2 Astra was used for the derivation of the lower bound and as a sparring partner to write an accessible exposition. All proofs were written or checked by at least one of the authors who take full responsibility for the content of this paper.}

\nolinenumbers 

\ArticleNo{1}

\usepackage{tikz}
\usepackage{todonotes}
\usetikzlibrary{matrix,positioning}
\usepackage{dsfont}
\usepackage[ruled,vlined]{algorithm2e}
\crefname{algocf}{algorithm}{algorithms}
\Crefname{algocf}{Algorithm}{Algorithms}
\providecommand{\occurrenceCount}{oc}
\providecommand{\ones}{\mathds{1}}

\providecommand{\sparsifier}{\varphi}
\providecommand{\aggregator}{\mu}
\providecommand{\DualSparsifier}{\hat \varphi}
\providecommand{\DualAggregator}{\hat \mu}

\begin{document}
\maketitle
\begin{abstract}
The question whether the fractional biclique partition number is multiplicative was disproven using a graph called Domino graph. This raises the natural question of what the asymptotic fractional biclique partition number of the Domino graph is.

Ghosal and Karrenbauer compute the fractional biclique partition number of the Domino graph for $k\le 5$ over weeks using column generation on a machine with 256 GB of RAM. We improve their upper bound by exploiting the symmetries of general bipartite graphs and their Kronecker powers to reduce the number of constraints that must be considered explicitly from exponential to polynomial amounts. Our method to speed up the computation of the fractional biclique partition number and reduce the size of the LP can be used for Kronecker powers of any non-trivial bipartite graph. With our approach, the upper bound on the asymptotic fractional biclique partition number of the Domino graph is improved from 2.3728 to 2.3601 by exploiting symmetry and using column generation. Our algorithm reproduces the results of previous work by Ghosal and Karrenbauer for Kronecker powers one to five in under 6 minutes instead of multiple weeks and additionally finds upper bounds for the sixth and seventh Kronecker powers of the Domino graph using the same machine with 256 GB of RAM as in the previous work. Moreover, we prove that the asymptotic fractional biclqique partition number of the Domino is strictly larger than its biclique cover number. That is, we present a family of dual feasible solutions for each Kronecker power $k$. Their objective values scale as $\rho^k$ for some $\rho > 2.21$. For the sake of exposition, we have not pushed for a better 2nd decimal digit. We conjecture that the asymptotic fractional biclique partition number of the Domino lies strictly between 2.24 and 2.25, respectively. 
\end{abstract}

\section{Introduction}
\label{sec:Introduction}
We present a general procedure to compute the fractional biclique partition number of bipartite graphs, using the symmetries of Kronecker products and other symmetries of the graph. By applying our method to the Domino graph, we reproduce all known results for Kronecker powers $k=1,...,5$ in under 6 minutes instead of the multiple weeks that were needed before. Additionally, we were able to improve the upper bounds of the asymptotic fractional biclique partition number of the Domino graph. 

The biclique partition number has been studied extensively in graph theory and linear algebra, where it is called the binary rank \cite{watts2006fractional, pinto2014bicliquecoverspartitions, HavivParnas2022BinaryBooleanRegular, JCTB1991BicliqueSemiringRanks}. It has applications to communication and information theory \cite{communicationTheory,beasley2013communication}.

Both the fractional biclique partition number \cite{watts2006fractional} and the biclique covering number \cite{pinto2014bicliquecoverspartitions} are lower bounds of the biclique partition number. 
While the biclique \textit{partition} number is defined as the minimum number of bicliques needed to cover every edge \textit{exactly once}, the biclique \textit{covering} number is the minimum number of bicliques needed to cover every edge \textit{at least once}.

The (fractional) biclique partition number is equivalent to the (fractional) binary rank, while the (fractional) biclique covering number is equivalent to the (fractional) Boolean rank. 
The biclique covering number is only sub-multiplicative \cite{watts2001boolean}, while its fractional relaxation is multiplicative \cite{watts2006fractional}.
The fractional biclique partition number is sub-multiplicative but not multiplicative \cite{GhosalKarrenbauer2025SEAEngineering}. By Fekete, the asymptotic fractional biclique partition number that we analyze must exist \cite{Fekete1923}. 
The longstanding open question of whether the biclique partition number, or equivalently the binary rank, is multiplicative was discussed by Watson \cite{multiplicativeRank}. Shitov published a non-peer-reviewed manuscript in July 2026 \cite{shitovfactoring}, which claims to prove that the biclique partition number is not multiplicative but sub-multiplicative.

The question of what the asymptotic \textit{fractional} biclique partition number of the Domino graph is was posed by Ghosal and Karrenbauer \cite{GhosalKarrenbauer2025SEAEngineering}.
They discovered that for a small graph called the Domino graph, the fractional biclique partition number is sub-multiplicative but not multiplicative. 

For \textit{mixed-integer} programs, there are multiple ways to include orbits to speed up branch-and-bound \cite{pfetsch2019computational}.
There is also work on the construction of new LPs: Changing the LP itself also happens in symmetry-breaking methods using lexicographical order \cite{salvagnin2018symmetry} or orbitopes \cite{hojny2018extended,kaibel2008packing}. We also use lexicographical orders in our implementation, but our approach is different from orbitopes, as they remove all but one representation of an orbit, while we use symmetrization to generate completely new representations for orbits.

Symmetrization is a method used in representation and invariant theory: The Reynolds operator projects elements onto an invariant subspace and can also be used to exploit symmetries in semidefinite programming \cite{Sturmfels1993, gatermann2004symmetry}.
B{\"o}di, Herr and Joswig found ways to apply symmetrization to speed up solving LPs and ILPs \cite{symmetryLikeOurs}. We follow a similar approach, but specialize it for fractional biclique partitions and combine it with column generation. 

Even our version of the fractional biclique partition LP gets so big that enumerating all columns of the LP is impossible for $k>3$. For this reason, we use column generation \cite{ColumnGeneration}\cite[Chapter~ 11]{ILPBuch}. In column generation, not all columns of the LP are computed before solving the LP. Instead, the LP is solved iteratively by adding new columns, so in our case new (symmetrizations of) bicliques, in every iteration. To find the columns which improve the best valid solution that was found in previous iterations, we search for violated constraints in the dual of the LP. For this, we model the pricing problem as a quadratic unconstrained binary optimization (QUBO) problem, sometimes also called an unconstrained binary quadratic programming (UBQP) problem \cite{QUBO}, as well as mixed-integer programs \cite[Chapter~1]{ILPBuch}.

The source code and certificates for the upper bounds are available in the accompanying repository \cite{herrmann2026code}.

\section{Preliminaries and Notation}
\label{sec:PreliminariesAndNotation}
A graph $G=(V,E)$ is \textit{bipartite} if there exist disjoint sets $L,R$ with $L\dot \cup R=V$ and, for every edge $\{u,v\}\in E$, either $u\in L$ and $v\in R$ or $u\in R$ and $v\in L$.

As there exist two sets $L$ and $R$ that together contain all nodes, it is standard to draw bipartite graphs such that all nodes in $L$ are on the left side and all nodes in $R$ are on the right side such that all edges connect some node on the left to some node on the right. In this paper we therefore call nodes in these sets \textit{left nodes} and \textit{right nodes}.

\begin{figure}[htp]
\hfill
\begin{minipage}{0.2 \textwidth}
\[
D:=\begin{bmatrix}
0 & 1 & \color{red}1 \\
1 & 1 & 1 \\
1 & 1 & 0
\end{bmatrix}
\]    
\end{minipage}
\hfill
\begin{minipage}{0.2 \textwidth}
\begin{tikzpicture}
  [
    every node/.style={draw, circle},
    node distance=1cm
  ]

  \node (0) {0};
  \node[right of=0] (3) {5};
  \node[below of=0] (1) {1};
  \node[right of=1] (4) {4};
  \node[below of=1] (2) {2};
  \node[right of=2] (5) {3};

  \draw[color=red] (0) -- (3);
  \draw (0) -- (4);
  \draw (1) -- (3);
  \draw (1) -- (4);
  \draw (1) -- (5);
  \draw (2) -- (4);
  \draw (2) -- (5);
\end{tikzpicture}
\end{minipage}
\hfill $ $
    \caption{The Domino graph represented as a biadjacency matrix and as a bipartite graph. We highlight one edge in red in both representations to illustrate the one-to-one correspondence.}
    \label{fig:domino}
\end{figure}
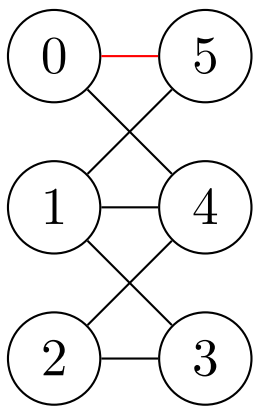

A very relevant bipartite graph is the Domino graph $D$ with six nodes and seven edges, shown in \Cref{fig:domino}. The graph is important as it is a small explicit example showing that the fractional biclique partition number is sub-multiplicative but not multiplicative \cite{GhosalKarrenbauer2025SEAEngineering}. 
A function $f$ is multiplicative if $f(X\otimes Y)=f(X)\cdot f(Y)$.
A function $f$ is sub-multiplicative if $f(X\otimes Y)\le f(X)\cdot f(Y)$.
Where $\otimes$ is the Kronecker product $$A\otimes B:= \begin{bmatrix}
    a_{00}B & ... &a_{0m}B\\
    \vdots & \ddots & \vdots \\
    a_{n0}B & ... & a_{nm}B
\end{bmatrix}.$$
When taking the Kronecker product of bipartite graphs $A=(V_A,E_A)$ and $B=(V_B,E_B)$, the result is again a bipartite graph.
The new nodes are tuples $(a,b)$, where $a$ is a node in $A$ and $b$ is a node in $B$, such that $a$ and $b$ are either both left nodes or both right nodes of $A$ and $B$, respectively. In addition, there is an edge $\{(a_1,b_1),(a_2,b_2)\}$ whenever both $\{a_1,a_2\}\in E_A$ and $\{b_1,b_2\}\in E_B$.

Another way to represent bipartite graphs $G=(L\dot \cup R,E)$ are biadjacency matrices. A biadjacency matrix $A$ is a matrix with $|L|$ rows and $|R|$, columns, where $A_{i,j}=1$ exactly if $\{i,j\}\in E$, else $A_{i,j}=0$.
As biadjacency matrices and bipartite graphs are in one-to-one correspondence, we will seamlessly switch between the two representations whenever appropriate.

A \textit{biclique} $B=(L'\dot \cup R',E')$ of $G$ is a complete bipartite subgraph of $G$ with $\emptyset\neq L'\subseteq L $ and $\emptyset\neq R'\subseteq R$.
The set of all bicliques of a graph $G$ will be written as $\mathcal B(G)$.
A bipartite graph $G=(L\dot\cup R,E)$ is complete whenever every pair $u\in L, v\in R$ has a connection $\{u,v\}\in E$.

Every biclique of a bipartite graph $G= (L\,\dot\cup\, R, E)$ can be represented as the product of two vectors $\ell\in \{0,1\}^{|L|}$ and $r\in \{0,1\}^{|R|}$ that have a 1 entry for all nodes selected in $L$ or $R$, respectively, and zero entries everywhere else, such that $\ell r^T$ is a matrix representing the biclique's edges.

Let $G=(V_G,E_G)$ and $G'=(V_{G'},E_{G'})$ be graphs and $B=(V_B,E_B)$ a biclique. We write $G'\subseteq G$ whenever both $V_{G'}\subseteq V_{G}$ and $E_{G'}\subseteq E_G$. The same notation is also used for bicliques, so $B\subseteq G$ whenever both $V_{B}\subseteq V_{G}$ and $E_{B}\subseteq E_G$. 

For ease of notation, we also use $v\in G$ meaning $v\in V_G$ and $e\in G$ meaning $e\in E_G$ whenever the types of $v$ and $e$ are clear. We do the same for bicliques: We write $v\in B$ meaning $v\in V_B$ and $e\in B$ meaning $e\in E_B$ whenever the types of $v$ and $e$ are clear.

A \textit{(fractional) biclique partition} \cite{watts2006fractional} of the graph $G$ assigns every biclique $B_i$ of $G$ a weight $w_i\in\{0,1\}$ (a weight $w_i\in[0,1]$), such that for all edges $e$, the sum of the weights of the bicliques containing $e$ equals 1, so $\sum_{i:e\in B_i}w_i=1$. Vectors are column vectors unless explicitly displayed as rows. For column vectors $w$, $w'$, the expression $( w, w')$ denotes their vertical concatenation. Row vectors are displayed with spaces between their entries, as in a row of a matrix.

The biclique partition number of the graph $G$ is $$bp(G):=\min\{\sum_{b\in\mathcal B(G)}w_b:\bar Mw=\mathds 1,w_b\in\{0,1\}\}$$ with $\bar M_{e,B}=1$ iff edge $e\in B$, zero otherwise.
The \textit{fractional biclique partition number} of the graph $G$ is $$bp_f(G):=\min\{\sum_{b\in\mathcal B(G)}w_b:\bar Mw=\mathds 1,w_b\in [0,1]\}$$ with $\bar M_{e,B}=1$ iff edge $e\in B$, zero otherwise.

The biclique partition number of the Domino graph is 3, which can be seen by exhaustive case analysis over all bicliques. There are multiple partitions yielding this result. One of them is:
\begin{align}\label{bicliquePartitionDom}
\begin{bmatrix}
0 & 1 & 1 \\
1 & 1 & 1 \\
1 & 1 & 0
\end{bmatrix}
=
\begin{bmatrix}
0 & 1 & 1 \\
0 & 1 & 1 \\
0 & 0 & 0
\end{bmatrix}
+
\begin{bmatrix}
0 & 0 & 0 \\
1 & 0 & 0 \\
1 & 0 & 0
\end{bmatrix}
+
\begin{bmatrix}
0 & 0 & 0 \\
0 & 0 & 0 \\
0 & 1 & 0
\end{bmatrix}.
\end{align}
The fractional biclique partition number for the Domino graph is 2.5 \cite{GhosalKarrenbauer2025SEAEngineering}
\begin{flalign*}
\begin{bmatrix}
0 & 1 & 1 \\
1 & 1 & 1 \\
1 & 1 & 0
\end{bmatrix}
=\frac 1 2\left(
\begin{bmatrix}
0 & 1 & 1 \\
0 & 1 & 1 \\
0 & 0 & 0
\end{bmatrix}
+
\begin{bmatrix}
0 & 0 & 0 \\
1 & 1 & 0 \\
1 & 1 & 0
\end{bmatrix}
+
\begin{bmatrix}
0 & 1 & 1 \\
0 & 0 & 0 \\
0 & 0 & 0
\end{bmatrix}
+
\begin{bmatrix}
0 & 0 & 0 \\
0 & 0 & 0 \\
1 & 1 & 0
\end{bmatrix}
+
\begin{bmatrix}
0 & 0 & 0 \\
1 & 0 & 1 \\
0 & 0 & 0
\end{bmatrix}\right).
\end{flalign*}
The biclique partition number is equivalent to the binary rank \cite{GhosalKarrenbauer2025SEAEngineering}. 
The binary rank of a binary $n\times m$-matrix $A$ is $\text{rank}_{01}(A):=\min\{\ell: \exists U\in\{0,1\}^{n\times \ell},V\in\{0,1\}^{\ell\times m}\text{ s.t. }U\cdot V=A\}$.

Let $S$ be a set of bicliques that form a biclique partition on $G$. Then the set $S^2:=\{B_i\otimes B_j:B_i,B_j\in S\}$ is a valid biclique partition. The same is possible for fractional biclique partitions, where the biclique partitions are generated in the same way, and the weight of biclique $B_i\otimes B_j$ is $w_i\cdot w_j$.

Ghosal and Karrenbauer discovered that the fractional biclique partition number is not multiplicative, but only sub-multiplicative using the Domino graph \cite{GhosalKarrenbauer2025SEAEngineering}:
$bp_f(D\otimes D)=6<6.25=(bp_f(D))^2$.
This opens the question of what the limit of the fractional biclique partition number, or, equivalently, the asymptotic fractional binary rank of $D$, is, i.e., 
$$
\lim_{k \to \infty} \sqrt[k]{bp_f(D^{\otimes k})},
$$
which is guaranteed to exist by the sub-multiplicativity of the fractional biclique partition number and an application of Fekete's lemma \cite{Fekete1923}. Ghosal and Karrenbauer started to also look into this question, deriving a lower bound of 2 and an upper bound of 2.372713 \cite{GhosalKarrenbauer2025SEAEngineering}. 

Ghosal and Karrenbauer compute $\sqrt[k]{bp_f(D^{\otimes k})}$ for $k=1,...,5$ using column generation on a machine with 256 GB RAM, finding an upper bound of $2.372713$ for the asymptotic fractional binary rank \cite{GhosalKarrenbauer2025SEAEngineering}. For $k=6$, memory constraints prevent them from solving the full linear program (LP). However, they do not exploit any symmetries and ask whether it is possible to use symmetry to further improve the bounds. Analyzing the symmetry of the problem, we further close the gap by computing upper bounds for $k=1,...,7$, finding an upper bound of $2.360095$.

In this paper, we derive an LP, called the aggregated LP, that is equivalent to the linear problem just described but uses fewer variables. Our approach can be applied to any bipartite graph. 

\section{Symmetries of Kronecker Products of Bipartite Graphs}
\label{SymmetriesOfKroneckerProductsOfBipartiteGraphs}
Let $G=(V,E)$ be a graph. A bijective function $\pi:V\to V$ is an \textit{automorphism} of $G$ if $\{u,v\}\in E \iff \{\pi(u),\pi(v)\}\in E$ for all $u,v\in V$.
The \textit{automorphism group} of some graph $G$ is $Aut(G):=\{\pi:\pi\text{ is an automorphism of }G\}$.
The automorphism group of $D$ is given by
\[
Aut(D) := \left\{(),\> (0\, 2)(3\, 5),\> (0\, 3)(1\, 4)(2\, 5),\> (0\, 5)(1\, 4)(2\, 3) \right\}.
\]

Let $G=(V,E)$, $v \in V$. Let $A(G)\subseteq Aut(G)$ be a group acting on $V$. The set $[v] := \{ g\cdot v:\> g \in A(G)\}$ denotes the \emph{orbit} of node $v$.
    
Let $\{u,v\}\in E$. The set $[\{u,v\}] := \{ \{g\cdot u,g\cdot v\}:\> g \in A(G)\}$ denotes the \emph{orbit} of edge $\{u,v\}$.
For a node set $V$, let $[V]:=\{[v]:v\in V\}$ be the set of nonempty node orbits.
For an edge set $E$, let $[E]:= \{[e]:e\in E\}$ be the set of nonempty edge orbits.

The orbit partition induces an equivalence relation on $V$ and $E$ for any graph $G=(V,E)$.
The automorphism group of the Domino graph $D=(V_D,E_D)$ induces the node orbits $V_0 := [0] = \{0,2,3,5\}$ and $V_1 := [1] = \{1,4\}$, which partition the set of nodes $V_D$, so $[V_D]=\{[0],[1]\}$.

The following then shows the edge orbits, and the Domino graph biadjacency matrix, where the node and edge orbits are annotated.
\[
\begin{aligned}
  a:=[\{0,5\}] &= \bigl\{\{2,3\},\{0,5\}\bigr\},
    &\quad |a| &= 2 \\
  b:=[\{0,4\}] &= \bigl\{\{0,4\},\{2,4\},\{1,3\},\{1,5\}\bigr\},
    &\quad |b| &= 4 \\
  c:=[\{1,4\}] &= \bigl\{\{1,4\}\bigr\},
    &\quad |c| &= 1
\end{aligned}
\qquad\qquad
\bordermatrix{
          & {V_0} & {V_1} & {V_0} \cr
  {V_0} & \cdot       & \color{blue}b     & \color{red}a     \cr
  {V_1} & \color{blue}b     & \color{green}c     & \color{blue}b     \cr
  {V_0} & \color{red}a     & \color{blue}b     & \cdot       \cr
}
\]
$[E_D]=\{a,b,c\}$ denotes the set of all edge orbits of $D$.

Every Kronecker product of bipartite graphs has one automorphism subgroup in common: The permutation of Kronecker factors. For any graphs $G,H$ there is a permutation matrix $P$, such that $G\otimes H=P_L(H\otimes G)P_R^T$ \cite{KroneckerPermuation}. For any $n\times n$ matrices $C_1,...,C_k,C'_1,...,C'_k$, it holds that $(C_1\otimes ...\otimes C_k)(C'_1\otimes ...\otimes C'_k)=C_1C'_1\otimes...\otimes C_kC'_k$ \cite{KroneckerBuch}. Combining both properties, it is possible to swap of neighboring Kronecker factors of $G^{\otimes k}$. By repeated application it is possible to permutate the factors of $G^{\otimes k}$ in any order.

Using edge orbits, we write down bicliques that are similar to each other. We are \textit{not} considering biclique orbits. Instead, we classify valid bicliques according to the multiset of edge orbits they contain. For example, $\left\langle \begin{matrix}a\\b\end{matrix}\right\rangle$ is the set that contains all valid bicliques that have one edge of orbit $a$ and one edge of orbit $b$. Note that not every combination of one edge in $a$ and one edge in $b$ yields a valid biclique.

Let $G=(V,E)$ be a graph. The condensed formula of a biclique $B=(V_B,E_B)$, denoted by $CF(B)$, is  a vector in $\mathds R^{|[E]|}$ with $CF(B):=\sum_{e\in E_B} \ones_{[e]}$.
    
We write $\langle CF(B) \rangle$ or $\langle B \rangle$  for the equivalence class that contains all bicliques that have the same condensed formula as $B$. We call it the condensed formula class.

We write $\langle \mathcal B(G)\rangle := \{\langle B \rangle: B\in \mathcal B(G)\}$ for the set of condensed formula classes of a graph.
    
In the following, we give some condensed formula classes of the Domino graph.
\begin{align*}
   \langle b\rangle &:=\left\{\begin{bmatrix}
\cdot & 1 & \cdot \\
\cdot & \cdot & \cdot \\
\cdot & \cdot & \cdot
\end{bmatrix}
,\begin{bmatrix}
\cdot & \cdot & \cdot \\
1 & \cdot & \cdot \\
\cdot & \cdot & \cdot
\end{bmatrix}
,\begin{bmatrix}
\cdot & \cdot & \cdot \\
\cdot & \cdot & 1 \\
\cdot & \cdot & \cdot
\end{bmatrix}
,\begin{bmatrix}
\cdot & \cdot & \cdot \\
\cdot & \cdot & \cdot \\
\cdot & 1 & \cdot
\end{bmatrix}
\right\}  &|\langle b\rangle| = 4\\
\left\langle \begin{matrix}a\\b\end{matrix}\right\rangle &:= \left\{ \begin{bmatrix}
\cdot & 1 & 1 \\
\cdot & \cdot & \cdot \\
\cdot & \cdot & \cdot
\end{bmatrix}
, \begin{bmatrix}
\cdot & \cdot & 1 \\
\cdot & \cdot & 1 \\
\cdot & \cdot & \cdot
\end{bmatrix}
, \begin{bmatrix}
\cdot & \cdot & \cdot \\
1 & \cdot & \cdot \\
1 & \cdot & \cdot
\end{bmatrix}
, \begin{bmatrix}
\cdot & \cdot & \cdot \\
\cdot & \cdot & \cdot \\
1 & 1 & \cdot
\end{bmatrix}
  \right\} &|\left\langle \begin{matrix}a\\b\end{matrix}\right\rangle| = 4 \\
    \left\langle \begin{matrix}2b\\c\end{matrix}\right\rangle&:= \left\{ \begin{bmatrix}
\cdot & 1 & \cdot \\
\cdot & 1 & \cdot \\
\cdot & 1 & \cdot
\end{bmatrix}
, \begin{bmatrix}
\cdot & \cdot & \cdot \\
1 & 1 & 1 \\
\cdot & \cdot & \cdot
\end{bmatrix}
 \right\} &|\left\langle \begin{matrix}2b\\c\end{matrix}\right\rangle| = 2 \\
    \left\langle \begin{matrix}a\\2b\\c\end{matrix}\right\rangle&:= \left\{ \begin{bmatrix}
\cdot & 1 & 1 \\
\cdot & 1 & 1 \\
\cdot & \cdot & \cdot
\end{bmatrix}
, \begin{bmatrix}
\cdot & \cdot & \cdot \\
1 & 1 & \cdot \\
1 & 1 & \cdot
\end{bmatrix}
  \right\} 
    &|\left\langle \begin{matrix}a\\2b\\c\end{matrix}\right\rangle| = 2 
\end{align*}
Using condensed formulas we constract an LP that we call aggregated LP, which is equivalent to the original LP: Both problem formulations are very similar, but now we only consider how many edges of all possible edges of an orbit are used of all biliques that lie in one condensed formula class.
The aggregated LP is the minimization problem
\begin{align}
\min \left\{ \mathds{1}^T x :\> M x = \mathds{1},\> x \ge 0 \right\},\label{primal}
\end{align}
where $M_{[e],\langle B\rangle }:=\frac {oc([e],B)}{|[e]|}=\frac{\sum_{e\in [e]}\bar M_{e,B}}{|[e]|}$ for a fix biclique $B=(V_B,E_B)$, $oc([e],B)$ the number of edges in $[e]$ and $B$. Note that this formulation is very similar to the Reynolds operator \cite{Sturmfels1993}, but potentially reduces the number of rows. The dual problem is
\begin{align}
\max \left\{ \mathds{1}^T y :\> M^T y \le \mathds{1} \right\},\label{dual}
\end{align}
and can be used to compute lower bounds.
The proof that the primal and dual of the original and aggregated LPs are equivalent can be found in \Cref{EquivalenceLPs} of the appendix. The main idea is to show that every solution vector can be transformed into a solution vector of the other problem, with the same objective value by using the orbit-stabilizer theorem.
This reduces the number of bicliques we explicitly need to consider.

An example of a optimal condensed fractional biclique partition of the Domino graph is
$\langle a,2b,c\rangle+\langle a,b\rangle+\frac 1 2 \langle 2b\rangle$.
We prove that evenly distributing the weights given to a specific condensed formula class among all bicliques of that class will always yield a valid fractional biclique partition. We can transform $\langle a,2b,c\rangle+\langle a,b\rangle+\frac 1 2 \langle 2b\rangle$ back into a normal fractional biclique partition like this:

\begin{align*}
\begin{bmatrix}
0 & 1 & 1 \\
1 & 1 & 1 \\
1 & 1 & 0
\end{bmatrix}
=&~~~\,\underbrace{\frac 1 2
\begin{bmatrix}
0 & 1 & 1 \\
0 & 1 & 1 \\
0 & 0 & 0
\end{bmatrix}
+\frac 1 2
\begin{bmatrix}
0 & 0 & 0 \\
1 & 1 & 0 \\
1 & 1 & 0
\end{bmatrix}}_{ \langle a,2b,c\rangle}\\
&+\underbrace{\frac 1 4
\begin{bmatrix}
0 & 1 & 1 \\
0 & 0 & 0 \\
0 & 0 & 0
\end{bmatrix}
+\frac 1 4
\begin{bmatrix}
0 & 0 & 1 \\
0 & 0 & 1 \\
0 & 0 & 0
\end{bmatrix}
+\frac 1 4
\begin{bmatrix}
0 & 0 & 0 \\
1 & 0 & 0 \\
1 & 0 & 0
\end{bmatrix}
+\frac 1 4
\begin{bmatrix}
0 & 0 & 0 \\
0 & 0 & 0 \\
1 & 1 & 0
\end{bmatrix}}_{\langle a,b\rangle}\\
&+\underbrace{\frac 1 4
\begin{bmatrix}
0 & 1 & 0 \\
0 & 0 & 0 \\
0 & 1 & 0
\end{bmatrix}
+\frac 1 4
\begin{bmatrix}
0 & 0 & 0 \\
1 & 0 & 1 \\
0 & 0 & 0
\end{bmatrix}}_{\frac 1 2\langle 2b\rangle}.
\end{align*}
This can be generalized to all Kronecker powers and any bipartite graph. First, find the node and edge orbits; then condense all bicliques that behave similarly into condensed formula classes. Even if the underlying bipartite graph is not very symmetric, as long as it has at least one left node and at least two right nodes or vice versa, the automorphism group of its $k$-th Kronecker product always contains at least $k!$ elements.

When we consider any graph $G=(L\,\dot\cup\, R,E)$, $G^{\otimes k}$ has $|L|^k+|R|^k$ many nodes and $|E|^k$ many edges. Even if its automorphism group only consists of automorphisms that swap Kronecker factors, the number of node and edge orbits, and thus constraints is reduced from exponential to polynomial:

When we write its left nodes as tuples $(v_1,...,v_k)$ with $1\le v_i\le |L|$, we can use swap actions to order its node labels.
Let $x_i$ be the number of coordinates with entry $i$ for $1\le i\le |L|$.
Then, $x_1+...+x_{|L|}=k$.
Thus, similarly to the proof above, we can use sums to count the number of distinct tuples:
$$
\sum_{x_1=0}^k\sum_{x_2=0}^{k-x_1}...\sum_{x_{|L|-1}=0}^{k-x_1-...-x_{|L|-2}} 1 = \Theta(k^{|L|-1}).
$$
We can do the same for right node orbits and edge orbits and get that there are $\Theta(k^{|R|-1})$ right node orbits and $\Theta(k^{|E|-1})$ edge orbits.
For the $D^{\otimes 5}$ the automorphism subgroup that our program uses reduces the number constraints from $7^5=16.807$ (number of edges), to 56 constraints (number of edge orbits for subgroup of automorphisms).

\section{Pricing Problem}
\label{PricingProblem}
Like Ghosal and Karrenbauer we used column generation to speed up the running time \cite{GhosalKarrenbauer2025SEAEngineering}. They split the pricing problem into multiple subproblems, by solving it for every maximal biclique. In the aggregtated LP, instead of solving the pricing problem for every maximal biclique, it is enough to solve it for one representation of each maximal biclique condensed formula class of $D^{\otimes k}$, as all maximal bicliques of one condensed formula class lie in the same orbit, and can be transformed into each other by automorphisms. This reduces the number of subproblems from exponential $4^k$ to polynomial $\Theta(k^2)$. The proof for this claim can be found in \Cref{MaximalBicliquesSection} in the appendix. The following sections introduce some possible ways to implement the pricing problem, that we used. For easier computation, we multiplied every row $[e]$ of the aggregated LP by $|[e]|$, to avoid fractions.
\subsection{QUBO Problem}
The most basic way to solve the subproblem for a representative of a maximal biclique is to solve a \textbf{q}uadratic \textbf{u}nconstrained \textbf{b}inary \textbf{o}ptimization (QUBO) problem with Gurobi.
In our use case, the QUBO problem has a variable for every node of the representative and maximizes $\sum_{\{i,j\}\in E} x_ix_jv_{ij}$, where $v_{ij}$ is the value of edge orbit $[\{i,j\}]$ that we obtain from the dual solution of the restricted master problem.
Note that $v_{ij}$ can be any real number and does not need to be positive.

We also checked whether linearization of the QUBO problem improves the running time, but noticed no difference.
\subsection{Compressing Node Orbits}\label{compressingNodeOrbits}
The following idea only works for some automorphisms. It especially does not work for automorphisms that permute Kronecker factors. 

The following orbits can be constructed by a subgroup of automorphisms of $D^{\otimes k}$, which we call mirroring of Kronecker factors.
The orbit $L_{x_1,...,x_k}^k$ of $D^{\otimes k}=(L\dot\cup R,E)$ is defined as $$L_{x_1,...,x_k}^k := \{(v_1,...,v_k)\in L: \forall i.x_i=1\iff v_i=1\}$$ for binary $x_1,...,x_k$. The orbit  $R_{y_1,...,y_k}^k$ is defined as $$R_{y_1,...,y_k}^k := \{(v_1,...,v_k)\in R: \forall i. y_i=1\iff v_i=4\}$$ for binary $y_1,...,y_k$.

It is possible to count, for every orbit, how many nodes of this orbit are part of the best subbiclique of the maximal biclique. 

We also use this condensed representation of nodes in our certificates. For every biclique, we count for every node orbit how many nodes lie in that orbit. Our verifier then reconstructs bicliques from this representation.

Consider some left node $u$ of some maximal biclique $B=(L_B\dot\cup R_B,E_B)$, where $L_B$ is the set of all left nodes and $R_B$ is the set of all right nodes of the maximal biclique. Then we represent all nodes in $B$ of node orbit $[u]$ by a single integer variable $0\le x_{[u]}\le |[u]\cap L_B|$. Similarly, for right nodes $w$, we represent all nodes in $B$ of node orbit $[w]$ by a single integer variable $0\le y_{[w]}\le |[w]\cap R_B|$. With this condensed version of the problem, we then maximize the objective $$\sum_{[u]\in [L_B]}\sum_{[w]\in [R_B]} x_{[u]}y_{[w]}v_{u,w}.$$ 

\subsection{Compressing Edge Orbits}\label{compressingEdgeOrbits}

Consider once again the QUBO problem for maximal biclique $B=(L\,\dot\cup\, R,E)$, where $L$ is the set of all left nodes of the maximal biclique and $R$ is the set of all right nodes of the maximal biclique:
$$\sum_{u\in L} \sum_{w\in R} v_{uw} x_u x_w = \sum_{u\in L} x_u \sum_{w\in R} v_{uw} x_w.$$

The weight $v_{uw}$ is the same for all right nodes that form the same edge orbit with the left node. To express this, we define the relation $\sim :=\{([e],u):\exists w.\{u,w\}\in [e]\}$. $[e]\sim u$ when there exists a node $w$ such that the edge $\{u,w\}\in[e]$. Let $v'_{[e]}$ be the value of edge orbit $[e]$. With this, we can rewrite the problem from above:
\begin{align*}
\sum_{u\in L} \sum_{w\in R} v_{uw} x_u x_w &= \sum_{u\in L} x_u \sum_{w\in R} v_{uw} x_w \\
&= \sum_{u\in L} x_u \sum_{[e] \sim u} v'_{[e]} \sum_{\{u,w\} \in [e], w\in R} x_w \\
&= \sum_{u\in L} \sum_{[e] \sim u} v'_{[e]} \cdot \underbrace{x_u\sum_{\{u,w\} \in [e], w\in R} x_w}_{=: z_{u,[e]}}.
\end{align*}
We can introduce the continuous variable $z_{u,[e]}$ which linearizes the product at the back of the sum. To use the minimum number of constraints, we add different constraints for positive and negative $v'_{[e]}$. This leads to a mixed-integer linear program with the same optimal objective value as the QUBO described above, even though it is possible to compute temporary objective values that could not be computed in the original QUBO. As the variables $x_i$ are always valid, and we only use them to reconstruct the violated constraints, it is fine for us to use the linearized mixed-integer program, even when we terminate the optimization early. Any objective value of a biclique that is computed using the linearization of the above problem is always a lower bound of the objective value of the biclique in the original problem. We construct the following mixed-integer linear program: 
\begin{align*}
\max &~~~\sum_{u\in L} \sum_{[e] \sim u} v'_{[e]} \cdot z_{u,[e]}  \\
\text{s.t. for all }u\in L,[e]\sim u:\\  
0 &\le z_{u,[e]},&\text{if }v'_{[e]} < 0\\ 
\sum_{\{u,w\} \in [e], w\in R} x_w &\le  z_{u,[e]} + |[e]| \cdot (1-x_u) & \text{if }v'_{[e]} < 0 \\
z_{u,[e]} &\le |[e]| \cdot x_u,&\text{if }v'_{[e]} \ge 0\\
z_{u,[e]} &\le \sum_{\{u,w\} \in [e], w\in R} x_w  & \text{if }v'_{[e]} \ge 0 \\
& x_u \in \{0,1\},  x_w \in \{0,1\}. 
\end{align*}

\section{Additional Strategies}
\label{additionalStrategies}
The main problem we have for all implementations of the pricing problem is that the representative of some bicliques get too large. Solving the subproblem for $k=6$ the program runs out of memory for one specific maximal biclique before determining whether any violated constraint exists, while all other subproblems are able to compute that no further violated constraints exist. For this reason we implemented multiple additional strategies:

Any violated constraint found in the dual has the potential to improve the primal. Therefore, it is not necessary to always search for the most violated constraint. We implemented an object interrupt that interrupts Gurobi when enough violated constraints are found and some time has passed. Requiring a minimum number of violated constraints seemed to be disadvantageous, so we just checked whether one biclique was found. 
When a biclique is found, we only interrupt after a certain amount of additional time has passed. We tried different amounts but did not notice much of a difference. Therefore, we removed the additional wait.
Interrupting early improved the running time of early iterations of our column generation and made it possible to further decrease the upper bound for $k=6$ and $k=7$.

As memory consumption was a bigger concern than time consumption, we also tried to reduce the memory needed for solving every subproblem. Let $l$ be the number of left nodes of the maximal biclique $B^{max}$. Then one can solve $l$ subproblems instead of one by adding the extra constraint $x_{v_1}+...+x_{v_l}=l'$, where $v_1,...,v_l$ are all left nodes of the maximal biclique and $1\le l'\le l$. However, for some $l'$, we still run out of memory before validating that there are no violated constraints.

We leave out all hard bicliques first. We solve the subproblem for all other bicliques until no violated constraints are found in any of them. Only after that do we run Gurobi on the bicliques which we know to run into memory limits. When we find a violated constraint, we can then once again search for violated constraints in all other maximal bicliques.
This enabled us to further improve the upper bound for $k=6$ and $k=7$. 

To improve as much as possible in as little time as possible, we use a time limit for every subproblem. The calculations of Gurobi are interrupted whenever the time limit is reached or after finding violated constraints. As long as there are bicliques for which Gurobi still finds violated constraints in the given time, we do not increase the time limit. Only when Gurobi does not find violated constraints in the time limit for any biclique do we double the time limit. We start with only 140 seconds per problem. The algorithm terminates when Gurobi computes for all maximal bicliques that there is no subbiclique with negative reduced cost before being interrupted by the time limit. With this, it was possible to further improve the upper bounds for $k=6$ and $k=7$.

As all improved implementations of the subproblem compact different parts of the problem, sometimes one of them can compute a violated constraint with the given memory restrictions while the other does not. To compute our result for $k=6$, we first ran the subproblem implementation that compresses node orbits. Then we ran the subproblem implementation compressing edge orbits. Lastly, we once again ran the subproblem compressing node orbits by mirroring. Subsequent runs did not yield any further improvement in the objective value.

\section{Upper Bounds}
All our results were computed on a compute server with 24 physical cores and 48 logical Intel(R) Xeon(R) CPU E5-2680 v3 processors at 2.50GHz (instruction set [SSE2|AVX|AVX2]) and 256GB RAM. 
Our program code \cite{herrmann2026code} is open source and publicly available on GitHub. It uses Gurobi Optimizer version 13.0.0, which runs concurrent code using up to 24 threads on the compute cluster. We used the automorphism subgroup $(\mathbb Z_2)^k\rtimes S_k$ of $D^{\otimes k}$. The whole automorphism group and some intuition on used the automorphism subgroups of $D^{\otimes k}$ can be found in \Cref{theAutomorphismGroupOfD} in the appendix. We also explain how to derive the node and edge orbits in this appendix. The pseudocode in \Cref{pseudocode} shows the general behavior of our program. After it terminates we run the code again but switch out the implementation of pricing problem, until no violated constraints are found for any of the implementations. This can happen due to optimality or reaching memory limits. In some runs, we manually excluded selected maximal bicliques from pricing.
\begin{algorithm}[htbp]
initialize restricted master problem ($RMP$) with Kronecker product of 
    solutions of $D^{\otimes(k-1)}$ and $D$ or previous best found solution of $D^{\otimes k}$\;
$timelimit \gets 140sec$\;
$isTimeOut \gets false$\;
\While{\(\mathrm{true}\)}{
    $violatedConstraints \gets \varnothing$\;
    $isTimeOut\gets false$\;
    solve $RMP$ and obtain dual solution $y$\;
    \For{$maxBiclique$ in $maxBicliques$}{
        solve subproblem ($SP$) on maxBiclique using $timelimit$ and $y$\;
        add violated constraints of $SP$ to $violatedConstraints$\;
        $isTimeOut \gets isTimeOut | (status=timeOut)$\;
    }
    add $violatedConstraints$ to $RMP$\;
    \If{$|violatedConstraints| = 0$ and not $isTimeOut$}{
        break\;
    }
    \ElseIf{$|violatedConstraints| = 0$ and $isTimeOut$}{ 
        $timelimit \gets 2\cdot timelimit$\;
    }
    
}
\caption{Pseudocode of our program.}
\label{pseudocode}
\end{algorithm}

The time that passed between starting the program for a given Kronecker power of at most 5 and its final output of a certificate for a valid upper bound is presented in \Cref{tab:timeToCertificate}. The time displayed in the table started before computing the initial solution by taking the Kronecker product of the provided best bounds of $D$ and $D^{\otimes (k-1)}$ and ended after reaching optimality.

\begin{table}[htbp]
    \centering
    \begin{tabular}{c|cc|cc}
    & \multicolumn{2}{c|}{Edge orbit compression}
    & \multicolumn{2}{c}{Node orbit compression} \\
    \cline{2-5}
        k & time & number of iterations&time & number of iterations \\
        \hline
        1 & 0.08 seconds & 2 & 0.08 seconds & 2\\
        2 & 0.48 seconds & 2 & 0.52 seconds & 3\\
        3 & 3.64 seconds & 5 & 2.81 seconds & 4 \\
        4 & 19.74 seconds & 21 & 22.23 seconds & 20  \\
        5 & 445.24 seconds & 28& 292.82 seconds& 32
    \end{tabular}
    \caption{Time that passed between starting the program for a Kronecker power and getting the certificate, rounded to hundredths of a second. Computation was done using different subproblems additionally using early interrupts and incremental time limits.}
    \label{tab:timeToCertificate}
\end{table}
\begin{table}[htbp]
    \centering
    \begin{tabular}{c|c|c|c|c}
        $k$ & $bp_f(D^{\otimes k})$ & $ \sqrt[k]{ bp_f(D^{\otimes k})}$ & gap & rational upper bound\\
        \hline
        1 & 2.5 & 2.5 & 0\% & $\frac 5 2$ \\
        2 & 6 & 2.4495 & 0\% & 6\\
        3 & (13.8188) & (2.3997) & (0\%) & $\frac{29\cdot 71}{149}$\\
        4 & (32.0404) & (2.3792) & (0\%) & $\frac{7^2\cdot 1279}{2^2\cdot3\cdot 163}$\\
        5 & (75.2014) & (2.3728) & (0\%) & $\frac{199\cdot 30865223468665753}{2^6\cdot3\cdot 278881\cdot 1525376267}$\\
        6 & [(151.7085),174.5393] & [(2.3094),2.3641] &(2.369\%) & see verification files \cite{herrmann2026code} \\
        7 & [(183.2131),407.8547] & [(2.1051),2.3601] & (12.113\%) & see verification files \cite{herrmann2026code} \\
    \end{tabular}
    \caption{Results of our algorithm; the column \textit{rational solution value} contains the rational solution value of the best computed upper bound, computed with integer arithmetic. The columns $bp_f(D^{\otimes k})$ and $\sqrt[k]{ bp_f(D^{\otimes k})}$ are rounded up to the fourth decimal place for upper bounds and rounded down for lower bounds. Entries with only one value are rounded up versions of the rational solution value. Values in parentheses rely on Gurobi's floating-point arithmetic and can therefore contain rounding errors. The gap is the relative difference between the upper and lower bounds on $\sqrt[k]{bp_f(D^{\otimes k})}$, expressed as a percentage. These are the per-instance bounds from the experiments; stronger bounds, e.g., a better lower bound for $k=7$ could be obtained by other means.}
    \label{table:results}
\end{table}
We did not measure the exact time needed for $k=6$ and $k=7$, as we switched between several of the approaches described in \Cref{PricingProblem} and \Cref{additionalStrategies}. We estimate that computing the upper bound we found for $k=6$ takes in total three days of pure computing time, while computing the upper bound for $k=7$ took approximately two weeks of pure computing time. To reach the results at all, we iteratively swapped between computing the best possible bound with the subproblem using compression of edge orbits described in \Cref{compressingEdgeOrbits} and computing the best possible bound with the subproblem using the compression of node orbits described in \Cref{compressingNodeOrbits}. We also used increasing time limits and node sums and left out computations for hard bicliques whenever there were still violated constraints in other subproblems as described above.

\section{Lower Bounds}

For each $k$, the objective value of any feasible dual (\Cref{dual}) is a lower bound on $bp_f(D^{\otimes k})$. For the generation of lower bounds, it is convenient to write the dual in matrix form as follows.
\begin{align}
\max \left\{ tr(D^{\otimes k} Y): tr( B^T Y ) \le 1 \text{ for all binary rank-1 matrices }B \le D^{\otimes k} \right\}  
\end{align}
Observe that the $k$-th Kronecker power of a dual solution with only non-negative entries is a feasible solution for the dual of order $k$ with an objective value that is the $k$-th power of its objective value. However, such a dual solution and its $k$-th Kronecker power are also feasible for the corresponding fractional biclique cover problems, thus, their objective values are at most $2^k$. It is standard to split free variables into the difference of two non-negative variables, i.e., $Y = Y^+ - Y^-$ with $Y^+,Y^- \ge 0$. We use a similar but slightly different construction 
\[
Y_k = \frac{\rho^k}{1-q} \cdot \left[ P^{\otimes k} - q\cdot Q^{\otimes k}\right]
\]
with $P,Q \ge 0$, $tr(DP) = tr(DQ) = 1$, and $0 < q < 1$. Hence, $tr(D^{\otimes k} Y_k) = \rho^k$. The goal is now to find the largest $\rho$ and suitable matrices $P$ and $Q$ such that $tr(B^T Y_k) \le 1$ for all binary rank-1 matrices $B \le D^{\otimes k}$. Our strategy is to prove an upper bound of the form
\[
tr( B^T P^{\otimes k} ) \le \rho^{-k\cdot (1-q)} tr( B^T Q^{\otimes k})^q
\]
for all binary rank-1 matrices $B \le D^{\otimes k}$. To verify feasibility substitute $z = \rho^k tr( B^T Q^{\otimes k})$ and obtain
\begin{align*}
tr(B^T Y_k ) &\le \frac{z^q - qz}{1-q} \le 1
\end{align*}
because $f(z) = z^q - qz$ is concave for $0 < q < 1$ with a maximum at $z=1$.

With the symmetries in mind, we choose the following ansatz for some $x > 0$ to be determined later:
\begin{align*}
    P &= \frac{1}{Z_P} \begin{pmatrix}
    1 & x^4 & 1 \\
    x^4 & 0 & x^4 \\
    1 & x^4 & 1 
    \end{pmatrix}
    &
    Q &= \frac{1}{Z_Q} \begin{pmatrix}
    1 & x^5 & 1 \\
    x^5 & x^{10} & x^5 \\
    1 & x^5 & 1 
    \end{pmatrix}
\end{align*}
with $Z_P = 2+4x^4$ and $Z_Q = 2+ 4x^5 + x^{10}$ for normalization. The entries of $P$ and $Q$ outside of the support of $D$ do not affect any of the considered traces. We choose them so that $P$ has rank two and $Q$ has rank one.

Let $B$ represent a biclique on the nodes $L_B\dot\cup R_B$ in $D^{\otimes k}$. Using the node orbit compression from Section~\ref{compressingNodeOrbits}, we write $\ell(\lambda) := |L_B \cap L^k_{\lambda}|$ and $r(\mu) := |R_B \cap R^k_{\mu}|$ for $\lambda,\mu \in \{0,1\}^k$, where $|\lambda|$ denotes the number of center coordinates. Moreover, for $a,b \in \{0,1\}$, we define the slices
\[
\ell_a(\lambda') := \ell(a,\lambda'), \qquad r_b(\mu') := r(b,\mu'),
\]
where $\lambda',\mu' \in \{0,1\}^{k-1}$.
Since $Q = uu^T/Z_Q$ with $u = (1, x^5, 1)$ is a rank-1 matrix, we obtain
\[
tr(B^T Q^{\otimes k}) = Z_Q^{-k} \underbrace{\left(\sum_{\lambda \in \{0,1\}^k} \ell(\lambda)x^{5|\lambda|}\right)}_{=T_k(\ell)}\cdot\underbrace{\left(\sum_{\mu \in \{0,1\}^k} r(\mu)x^{5|\mu|}\right)}_{T_k(r)}.
\]
Observe that $T_k(\ell)$ is a linear functional that can also be defined recursively by
\[
T_k(\ell) := T_{k-1}(\ell_0) + x^5 T_{k-1}(\ell_1) \qquad T_0(\ell) := \ell(\emptyset),
\]
where $\ell(\emptyset)$ represents the number of occurrences of the node orbit determined by the prefix in $B$. $T_k(r)$ is defined likewise. We will use that recursion when we upper bound the trace for $P$.
Note that the zero center of $P$ yields the identity
\[
tr(B^T P^{\otimes k}) = Z_P^{-k} \sum_{\substack{\lambda,\mu \in \{0,1\}^k \\ \lambda^T \mu = 0}
} \ell(\lambda)r(\mu)x^{4(|\lambda|+|\mu|)} = Z_P^{-k} S_k(\ell,r)
\]
with the recursive definition of the bilinear form $S_k(\ell,r)$ by 
\[
S_k(\ell,r) := S_{k-1}(\ell_0,r_0) + x^4S_{k-1}(\ell_0,r_1) + x^4S_{k-1}(\ell_1,r_0), \qquad S_0(\ell,r) := \ell(\emptyset)\cdot r(\emptyset).
\]
This recursion helps us to unfold the Kronecker factors and bound them recursively using $T$ because they factor the $Q$-trace while the $P$-trace does not in general.

We now fix $q= 4/5$. Using Lemma~\ref{lem:factor}, we finally obtain
\begin{align*}
tr(B^T P^{\otimes k}) &= Z_P^{-k} \cdot S_k(\ell,r) \le \frac{\Gamma^{k/5}}{Z_P^{k}} \cdot T_k(\ell)^{4/5} \cdot T_k(r)^{4/5} \\
&= \left(\frac{Z_P^5}{Z_Q^{4} \Gamma}\right)^{-k/5} tr(B^T Q^{\otimes k})^{4/5} = \rho^{-k\cdot (1-q)} tr(B^T Q^{\otimes k})^{q}
\end{align*}

\begin{theorem}
    For every $x > 0$ and $k \ge 1$, the matrices $P$, $Q$ above yield
    \[
        \sqrt[k]{bp_f(D^{\otimes k})} \ge \frac{(2+4x^4)^5}{\Gamma\cdot(2+4x^5+x^{10})^4}.
    \]
    For $x = 4/5$, the rate is larger than $2.21$.
\end{theorem}

We note that this analysis can be optimized further by setting $q:= 43/53$, which makes the analysis more involved for a marginal improvement surpassing $2.22$ barely.\footnote{We have an AI-generated proof with an autoformalization that verifies in Lean claiming $2.244641 < \lim_{k\to\infty} bp_f(D^{\otimes k})^{1/k} < 2.25$, which can be found at \url{https://gitlab.mpi-klsb.mpg.de/karrenba/asymptoticbicliquepartition}. Neither proof nor formalization have been checked or understood by humans at the time of this writing.
} 

\clearpage
\bibliography{lipics-v2021-sample-article.bib}

@article{watts2006fractional,
  author={Valerie L. Watts},
  title={{Fractional Biclique Covers and Partitions of Graphs}}, 
  journal={The Electronic Journal of Combinatorics},
  year={2006},
  volume={13},
  pages={R74},
  DOI={10.37236/1100}
}

@article{pinto2014bicliquecoverspartitions,
  author       = {Trevor Pinto},
  title        = {{Biclique Covers and Partitions}},
  journal      = {Electron. J. Comb.},
  volume       = {21},
  number       = {1},
  eid={P1.19},
  year         = {2014},
  doi          = {10.37236/3595},
  bibsource    = {dblp computer science bibliography, https://dblp.org}
}

@InProceedings{GhosalKarrenbauer2025SEAEngineering,
  author =	{Angikar Ghosal and Andreas Karrenbauer},
  title =	{{Engineering Insights into Biclique Partitions and Fractional Binary Ranks of Matrices}},
  booktitle =	{23rd International Symposium on Experimental Algorithms (SEA 2025)},
  pages =	{18:1--18:12},
  series =	{Leibniz International Proceedings in Informatics (LIPIcs)},
  ISBN =	{978-3-95977-375-1},
  ISSN =	{1868-8969},
  year =	{2025},
  volume =	{338},
  editor =	{Petra Mutzel and Nicola Prezza},
  publisher =	{Schloss Dagstuhl -- Leibniz-Zentrum f{\"u}r Informatik},
  address =	{Dagstuhl, Germany},
  URN =		{urn:nbn:de:0030-drops-232568},
  doi =		{10.4230/LIPIcs.SEA.2025.18}
}

@article{HavivParnas2022BinaryBooleanRegular,
title = {{On the binary and Boolean rank of regular matrices}},
journal = {Journal of Computer and System Sciences},
volume = {134},
pages = {73-86},
year = {2023},
issn = {0022-0000},
doi = {10.1016/j.jcss.2023.01.005},
author = {Ishay Haviv and Michal Parnas},
}

@article{JCTB1991BicliqueSemiringRanks,
title = {{Biclique Coverings of Regular Bigraphs and Minimum Semiring Ranks of Regular Matrices}},
journal = {Journal of Combinatorial Theory, Series B},
volume = {51},
number = {1},
pages = {73-89},
year = {1991},
issn = {0095-8956},
doi = {10.1016/0095-8956(91)90006-6},
author = {David A Gregory and Norman J Pullman and Kathryn F Jones and J.Richard Lundgren},
}

@article{10.1214/aos/1176344621,
author = {Jan R. Magnus and H. Neudecker},
title = {{The Commutation Matrix: Some Properties and Applications}},
volume = {7},
journal = {The Annals of Statistics},
number = {2},
publisher = {Institute of Mathematical Statistics},
pages = {381 -- 394},
year = {1979},
doi = {10.1214/aos/1176344621},
}

@article{KroneckerPermuation,
author = {Harold V. Henderson and S. R. Searle},
title = {{The vec-permutation matrix, the vec operator and Kronecker products: a review}},
journal = {Linear and Multilinear Algebra},
volume = {9},
number = {4},
pages = {271--288},
year = {1981},
publisher = {Taylor \& Francis},
doi = {10.1080/03081088108817379},
}

@article{Fekete1923,
author = {M. Fekete},
journal = {Mathematische Zeitschrift},
pages = {228-249},
title = {{Über die Verteilung der Wurzeln bei gewissen algebraischen Gleichungen mit ganzzahligen Koeffizienten}},
url = {http://eudml.org/doc/167739},
volume = {17},
year = {1923},
}

@article{pfetsch2019computational,
  title={{A computational comparison of symmetry handling methods for mixed integer programs}},
  author={Marc E Pfetsch and Thomas Rehn},
  journal={Mathematical Programming Computation},
  volume={11},
  number={1},
  pages={37--93},
  year={2019},
  publisher={Springer}
}

@inproceedings{salvagnin2018symmetry,
  title={{Symmetry Breaking Inequalities from the Schreier-Sims Table}},
  author={Domenico Salvagnin},
  booktitle={International Conference on the Integration of Constraint Programming, Artificial Intelligence, and Operations Research},
  pages={521--529},
  year={2018},
  organization={Springer}
}

@inproceedings{hojny2018extended,
  title={{Extended Formulations for Column Constrained Orbitopes}},
  author={Christopher Hojny and Marc E Pfetsch and Andreas Schmitt},
  booktitle={Operations Research Proceedings 2017: Selected Papers of the Annual International Conference of the German Operations Research Society (GOR), Freie Universit{\"a}t Berlin, Germany, September 6-8, 2017},
  pages={197--203},
  year={2018},
  organization={Springer}
}

@article{kaibel2008packing,
  title={{Packing and partitioning orbitopes}},
  author={Volker Kaibel and Marc Pfetsch},
  journal={Mathematical Programming},
  volume={114},
  number={1},
  pages={1--36},
  year={2008},
  publisher={Springer}
}

@book{KroneckerBuch,
    title={{Kronecker Product of Matrices and Applications}},
    author={Willi-Hans Steeb},
    year={1991},
    isbn={3-411-14811-X},
    publisher={Bibliographisches Institut}
}

@article{mirafzal2020automorphism,
  title={{On the automorphism groups of connected bipartite irreducible graphs}},
  author={S Morteza Mirafzal},
  journal={Proceedings-Mathematical Sciences},
  volume={130},
  number={1},
  year={2020},
  publisher={Springer}
}

@article{multiplicativeRank,
         author={Thomas Watson},
         title={{Nonnegative Rank vs. Binary Rank}},
         journal={Chicago Journal of Theoretical Computer Science},
         volume={2016},
    number={2},
    month={2},
    year={2016}
}

@article{QUBO,
  title={{The unconstrained binary quadratic programming problem: a survey}},
  author={Kochenberger, Gary and Hao, Jin-Kao and Glover, Fred and Lewis, Mark and L{\"u}, Zhipeng and Wang, Haibo and Wang, Yang},
  journal={Journal of combinatorial optimization},
  volume={28},
  number={1},
  pages={58--81},
  year={2014},
  publisher={Springer}
}

@inbook{ColumnGeneration,
author = {Lübbecke, Marco E.},
publisher = {John Wiley \& Sons, Ltd},
isbn = {9780470400531},
title = {{Column Generation}},
booktitle = {Wiley Encyclopedia of Operations Research and Management Science},
doi = {10.1002/9780470400531.eorms0158},
year = {2011},
}

@article{symmetryLikeOurs,
  title={{Algorithms for highly symmetric linear and integer programs}},
  author={Richard B{\"o}di and Katrin Herr and Michael Joswig},
  journal={Mathematical Programming},
  volume={137},
  number={1},
  pages={65--90},
  year={2013},
  publisher={Springer}
}

@article{watts2001boolean,
  title={{Boolean rank of Kronecker products}},
  author={Watts, Valerie L},
  journal={Linear Algebra and its Applications},
  volume={336},
  number={1-3},
  pages={261--264},
  year={2001},
  publisher={Elsevier}
}

@article{communicationTheory,
title = {{Some improved bounds on communication complexity via new decomposition of cliques}},
journal = {Discrete Applied Mathematics},
volume = {166},
pages = {249-254},
year = {2014},
issn = {0166-218X},
doi = {10.1016/j.dam.2013.09.015},
author = {Kazuyuki Amano},
}

@article{beasley2013communication,
  title={{Communication Complexity, Linear Optimization, and lower bounds for the nonnegative rank of matrices (Dagstuhl Seminar 13082)}},
  author={Beasley, LeRoy B and Klauck, Hartmut and Lee, Troy and Theis, Dirk Oliver},
  journal={Dagstuhl Reports},
  volume={3},
  number={2},
  pages={127--143},
  year={2013},
  publisher={Schloss Dagstuhl--Leibniz-Zentrum f{\"u}r Informatik}
}

@article{gatermann2004symmetry,
  title={{Symmetry groups, semidefinite programs, and sums of squares}},
  author={Gatermann, Karin and Parrilo, Pablo A},
  journal={Journal of Pure and Applied Algebra},
  volume={192},
  number={1-3},
  pages={95--128},
  year={2004},
  publisher={Elsevier}
}

@Inbook{Sturmfels1993,
author="Sturmfels, Bernd",
title={{Invariant theory of finite groups}},
bookTitle="Algorithms in Invariant Theory",
year="1993",
publisher="Springer Vienna",
address="Vienna",
pages="25--75",
isbn="978-3-7091-4368-1",
doi="10.1007/978-3-7091-4368-1_2",
}

@misc{shitovfactoring,
  title={{Factoring Kronecker Squares of Nonnegative Matrices with GPT-5.6 Sol}},
  author={Shitov, Yaroslav},
  url = "https://www.researchgate.net/publication/410803878_Factoring_Kronecker_squares_of_nonnegative_matrices_with_GPT-56_Sol",
  note = {Accessed: 2026-12-07},
  year = 2026
}

@phdthesis{Watts2001BicliqueCovers,
  author = {Watts, V. L.},
  title  = {{Biclique Covers and Partitions of Graphs}},
  school = {Department of Mathematics and Statistics, Queen's University},
  year   = {2001},
  type   = {Ph.D. thesis}
}

@misc{orbitStabilizerTheorem,
author={Milne, James S.},
title={{Group Theory (v4.00)}},
year={2021},
note={Available at www.jmilne.org/math/},
pages={139}
}

@misc{herrmann2026code,
  author       = {Herrmann, Lea},
  title        = {{Asymptotic Fractional Biclique Partition
                   Number of Bipartite Graphs}},
  year         = {2026},
  howpublished = {\url{https://github.com/Katharina003/Asymptotic-Fractional-Biclique-Partition-Number-of-Bipartite-Graphs/}},
  note         = {Source code and certificates; accessed: 2026-11-20},
}

@book{ILPBuch,
  author    = {Laurence Wolsey},
  title     = {{Integer Programming}},
  publisher = {John Wiley \& Sons},
  year      = {2020},
  isbn      = {9781119606475},
  doi       = {10.1002/9781119606475}
}
\clearpage
\appendix
\section{Equivalence of the Original and Aggregated LPs}
\label{EquivalenceLPs}
The polyhedra that are used in the aggregated and in the original LP can be written as follows:
$$P_{aggr}:=\{x :\> M x = \mathds{1},\> x \ge 0 \},$$ $$ P_{original}:=\{\bar x :\> \bar M \bar x = \mathds{1},\> \bar x \ge 0 \}.$$
We verify that the original LP and aggregated LP agree on the optimum objective value, so $$\min \{\mathds{1}^T x :\> x\in P_{aggr} \}=\min \{\mathds{1}^T \bar x :\> \bar x\in P_{original} \}.$$

Moreover, we provide linear maps that transform any point in $P_{aggr}$ into a point in $P_{original}$, and vice versa, while preserving the value of the objective function. This means that we can solve the aggregated LP and afterwards construct a feasible solution of the original LP with the same objective value.

Both LPs have a corresponding dual representation

$$\mathcal D_{aggr}:=\{y :\> M^T y \le \mathds{1}\},$$ $$ \mathcal D_{original}:=\{\bar y :\> \bar M^T \bar y \le \mathds{1} \},$$
for which we can also find linear maps preserving the objective value, which implies that
$$\max \{\mathds{1}^T y :y\in \mathcal D_{aggr} \}=\max \{\mathds{1}^T \bar y :\> \bar y\in \mathcal D_{original} \}.$$
To apply the orbit-stabilizer theorem to condensed formula classes we need the following lemma.
\begin{lemma}
    Let $G=(V,E)$ be a graph and $B$ a biclique. Then $\langle B\rangle = [B_1]\,\dot\cup\,[B_2]\,\dot\cup\, ...\,\dot\cup\, [B_i]$ for some bicliques $B_1,...,B_i$ and some integer $i\ge 1$.
    \label{UnionOfBicliqueOrbits}
\end{lemma}
\begin{proof}
    Let $B$ be fixed. Consider any biclique $B'=(V_{B'},E_{B'})\in\langle B\rangle$. Then it has some orbit $[B']$. Let $B''=(V_{B''},E_{B''})=g\cdot B'\in [B']$ be a biclique. As every edge $e\in E_{B'}$ is projected onto another edge $g\cdot e\in E_{B''}$ with $g\cdot e\in [e]$, we know that $oc([e],B'')=oc([e],B')$ for every $e$. Thus, the condensed formula stays the same for all $B''\in [B']$ and $[B']\subseteq \langle B\rangle$. Therefore, $\langle B \rangle$ is a union of biclique orbits. The union is disjoint, as orbits are equivalence classes and partition all bicliques into disjoint sets.
\end{proof}

\subsection{Primal}
In this section, we provide two linear maps $\sparsifier: P_{aggr}\to P_{original}$ and $\aggregator: P_{original}\to P_{aggr}$, which preserve the objective value. It directly follows that $\min \{\mathds{1}^T x :\> M x = \mathds{1},\> x \ge 0 \}=\min \{\mathds{1}^T \bar x :\> \bar M \bar x = \mathds{1},\> \bar x \ge 0 \}$.
First, we show that the image of the function is indeed a subset of $P_{original}$ or $P_{aggr}$ respectively. Then, we prove that the maps preserve the objective value.

\begin{definition}[Sparsifier]
    Let $G^{\otimes k}$ be a bipartite graph. The sparsifier is the linear map $\sparsifier:P_{aggr}\to P_{original}$, $$\sparsifier(x):=\sum_{B\in \mathcal B(G^{\otimes k})}\ones_B\cdot \frac {x_{\langle B\rangle}}{|\langle B\rangle|}.$$
\end{definition}

In summary, $\sparsifier$ evenly distributes the weight calculated for each condensed formula over all bicliques that have this condensed formula.
Intuitively, this means that all edges that are in the same orbit receive the same weight, as for every condensed formula class, each of them is contained in the same number of bicliques. We will affirm this intuition with the next lemma.

\begin{lemma}\label{LemmaEdgesum}
    Let $[e]$ be fixed and let $Mx=\ones$. Let $e_1,e_2\in[e]$. Then $\bar M_{e_1}\sparsifier(x)=\bar M_{e_2}\sparsifier(x)$.
\end{lemma}
\begin{proof}
    Let $[e]$ be fixed, $Mx=\ones$, $e_1,e_2\in [e]$.
    \begin{flalign*}
        &\bar M_{e_1}\sparsifier(x) \\
        &= \bar M_{e_1}\sum_{B\in \mathcal B(G^{\otimes k}) }\ones_B\cdot \frac {x_{\langle B\rangle}}{|\langle B\rangle|}&\text{def. }\sparsifier\\
        &= \sum_{B\in \mathcal B(G^{\otimes k}) }\bar M_{e_1,B}\cdot \frac {x_{\langle B\rangle}}{|\langle B\rangle|}&\text{def. }\bar M\\
        &= \sum_{\langle B\rangle \in \langle \mathcal B(G^{\otimes k}) \rangle}\sum_{[B']\subseteq \langle B\rangle}\sum_{B''\in [B']}\bar M_{e_1,B''}\cdot \frac {x_{\langle B\rangle}}{|\langle B\rangle|} &\langle\cdot\rangle,[\cdot]\text{ partition}\\
        &= \sum_{\langle B\rangle \in \langle \mathcal B(G^{\otimes k}) \rangle}\sum_{[B']\subseteq \langle B\rangle}\frac{|[B']|}{|A(G^{\otimes k})|}\sum_{g\in A(G^{\otimes k})}\bar M_{e_1,g\cdot B'}\cdot \frac {x_{\langle B\rangle}}{|\langle B\rangle|} &\text{orbit-stabilizer thm.}\\
        &= \sum_{\langle B\rangle \in \langle \mathcal B(G^{\otimes k}) \rangle}\sum_{[B']\subseteq \langle B\rangle}\frac{|[B']|}{|A(G^{\otimes k})|}\sum_{g\in A(G^{\otimes k})}\bar M_{g^{-1}e_1,B'}\cdot \frac {x_{\langle B\rangle}}{|\langle B\rangle|} &\text{existence of inverse}\\
        &= \sum_{\langle B\rangle \in \langle \mathcal B(G^{\otimes k}) \rangle}\sum_{[B']\subseteq \langle B\rangle}\frac{|[B']|}{|A(G^{\otimes k})|}\sum_{g\in A(G^{\otimes k})}\bar M_{g^{-1}\cdot e_2,B'}\cdot \frac {x_{\langle B\rangle}}{|\langle B\rangle|} &e_1\in[e_2]\\
        &= \sum_{\langle B\rangle \in \langle \mathcal B(G^{\otimes k}) \rangle}\sum_{[B']\subseteq \langle B\rangle}\frac{|[B']|}{|A(G^{\otimes k})|}\sum_{g\in A(G^{\otimes k})}\bar M_{e_2,g\cdot B'}\cdot \frac {x_{\langle B\rangle}}{|\langle B\rangle|} &\text{existence of inverse}\\
        &= \sum_{\langle B\rangle \in \langle \mathcal B(G^{\otimes k}) \rangle}\sum_{[B']\subseteq \langle B\rangle}\sum_{B''\in [B']}\bar M_{e_2,B''}\cdot \frac {x_{\langle B\rangle}}{|\langle B\rangle|} &\text{orbit-stabilizer thm.}\\
        &= \bar M_{e_2}\sum_{B\in \mathcal B(G^{\otimes k})}\ones_B\cdot \frac {x_{\langle B\rangle}}{|\langle B\rangle|}&\langle\cdot\rangle,[\cdot]\text{ partition}\\
        &=\bar M_{e_2}\sparsifier(x). &\text{def. }\sparsifier
    \end{flalign*}
\end{proof}
Using this lemma, we prove that the image of $\sparsifier$ is a subset of $P_{original}$ and that it preserves the objective value. 

\begin{theorem}
    Let $Mx=\ones$, $x\ge0$. Then $\sparsifier(x)\ge 0$, $\bar M\sparsifier(x)=\ones$ and $\ones^T x=\ones^T\sparsifier(x)$.
\end{theorem}

\begin{proof}
Define $\bar x:=\sparsifier(x)$. Then $\bar x\ge 0$ holds trivially as every entry of $\bar x$ is a sum over non-negative values. 
By \Cref{LemmaEdgesum}, for any edge orbit $[e']$ and edges $e_1,...,e_{|[e']|}\in [e']$, it holds that $\mathds 1_{e_1}^T\bar M\bar x=...=\mathds 1_{e_{|[e']|}}^T\bar M\bar x$.
 Hence, it is sufficient to prove for a fixed edge orbit $[e']$ that $\sum_{e\in [e']} \mathds 1_e^T \bar M\bar x=|[e']|$. Let $[e']$ be fixed. 
$\sum_{e\in [e']} \mathds 1_e^T \bar M\bar x=|[e']|$ holds, as
\begin{flalign*}
    &\sum_{e\in [e']}\mathds 1_e^T \bar M\bar x\\ 
    &= \sum_{\langle B\rangle \in \langle\mathcal B(G^{\otimes k})\rangle}\sum_{e\in [e']}\sum_{b\in \langle B\rangle} \bar M_{e,b}\bar x_b &\text{def. vector multiplication}\\
    &=\sum_{\langle B\rangle \in \langle\mathcal B(G^{\otimes k})\rangle}\frac {x_{\langle B\rangle}}{|\langle B\rangle |}\cdot(\sum_{e\in [e']}\sum_{b\in \langle B\rangle} \bar M_{e,b} ) &\text{def. }\bar x_b\\
    &= \sum_{\langle B\rangle \in \langle\mathcal B(G^{\otimes k})\rangle}( {x_{\langle B\rangle}}\cdot\frac {1} {|\langle B\rangle|}\cdot(oc({[e'],B)}\cdot|\langle B\rangle|)) &\text{$b$ has $oc([e'],b)$ edges in }[e']\\
    &=  \sum_{\langle B\rangle \in \langle\mathcal B(G^{\otimes k})\rangle}(oc({[e'],B})\cdot {x_{\langle B\rangle}}) &\text{cancellation}\\
    &=|[e']|\sum_{\langle B\rangle\in \langle \mathcal B(G^{\otimes k})\rangle}(M_{[e'],\langle B\rangle}x_{\langle B\rangle}) &M_{[e'],\langle B\rangle}=\frac {\occurrenceCount({[e'],B})}{|[e']|}\\
    &= |[e']|. &Mx=\ones
\end{flalign*}
Thus $\bar M\sparsifier (x)=\ones$. It remains to show that $\mathds 1^T\bar x=\mathds 1^Tx$: 
$$\sum_{b\in \mathcal B(G^{\otimes k}) } \bar x_b=\sum_{\langle B\rangle \in \langle\mathcal B(G^{\otimes k})\rangle}\sum_{b\in \langle B\rangle} \frac {x_{\langle B\rangle}}{|\langle B\rangle|}=\sum_{\langle B\rangle \in \langle\mathcal B(G^{\otimes k})\rangle}|\langle B\rangle| \frac {x_{\langle B\rangle}}{|\langle B\rangle|}=\sum_{\langle B\rangle \in \langle\mathcal B(G^{\otimes k})\rangle}x_{\langle B\rangle}.$$ 
So, $\mathds 1^T\sparsifier (x)= \mathds 1^Tx$.
\end{proof}

With this, we have shown that $$\min \{\mathds{1}^T \bar x :\> \bar x\in P_{original} \}\le\min \{\mathds{1}^T x :\> x\in P_{aggr} \},$$
as every feasible solution of the aggregated LP has a corresponding feasible solution in the original LP that has the same objective value.
Next, we show equality.
We define a linear map $\aggregator$ that transforms each $\bar x\in P_{original}$ into an $x\in P_{aggr}$. First, we show that the image of $\aggregator$ is indeed a subset of $P_{aggr}$. In addition, we prove that it preserves the objective value.

\begin{definition}[Aggregator]
    Let $G^{\otimes k}$ be a bipartite graph. The aggregator is the linear map $\aggregator:P_{original}\to P_{aggr}$,
    $$
    \aggregator(\bar x) := \sum_{B\in \mathcal B(G^{\otimes k})} \ones_{\langle B\rangle } \bar x_B.
    $$
\end{definition}

Intuitively, the aggregator sums up the weights of all bicliques that belong to the same condensed formula class.

\begin{theorem}
    Let $\bar M\bar x=\ones$, $\bar x\ge 0$. Then $\aggregator(\bar x)\ge 0$,  $M\aggregator(\bar x)=\ones$ and $\ones^T \bar x=\ones^T\aggregator(\bar x)$.
\end{theorem}

\begin{proof}
Define $x:= {\aggregator(\bar x)}$. Then $x\ge 0$ holds trivially, as each entry of $x$ is a sum of non-negative values.
$Mx=\mathds 1$, as for any fixed $[e]$,
\begin{align*}
    \mathds 1_{[e]}^TM_{} x&=\sum_{\langle B\rangle \in \langle \mathcal B(G^{\otimes k})\rangle } M_{[e],\langle B\rangle}x_{\langle B\rangle} &\text{matrix multiplication}\\
    &= \sum_{\langle B\rangle\in \langle \mathcal B(G^{\otimes k})\rangle} (\frac {\occurrenceCount({[e],B})}{|[e]|}\cdot\sum_{b\in \langle B\rangle} {\bar x_b} ) &\text{def. }x_{\langle B\rangle} \text{ and }M_{[e],\langle B\rangle}\\
    &= \frac 1 {|[e]|}\sum_{\langle B\rangle\in \langle \mathcal B(G^{\otimes k})\rangle}\sum_{b\in \langle B\rangle} (oc([e],b) \cdot {\bar x_b} ) &\text{distributivity}\\
    &= \frac 1 {|[e]|}\sum_{\langle B\rangle \in \langle \mathcal B(G^{\otimes k})\rangle}\sum_{b\in \langle B\rangle}((\sum_{e'\in [e]}\bar M_{e',b}) \cdot {\bar x_b} )  & \text{def. } oc(\cdot)\\
     &=\frac 1 {|[e]|}\cdot \sum_{e'\in [e]}\bar M_{e'} \bar x= \frac{|[e]|}{|[e]|}=1. &\bar M_{e'}\bar x=1
\end{align*}
Thus, $M\aggregator (\bar x)=\ones$. It remains to show that $\mathds 1^T\bar x=\mathds 1^Tx$: 

$$\sum_{\langle B\rangle }x_{\langle B\rangle} 
= \sum_{\langle B\rangle}\sum_{b\in \langle B\rangle}\bar x_b
=\sum_{B}\bar x_B.$$
Thus, $\mathds 1^T\bar x= \mathds 1^T\aggregator (\bar x)$.
\end{proof}

With this, we have proven that $$\min \{\mathds{1}^T x :\> x\in P_{aggr} \}=\min \{\mathds{1}^T \bar x :\> \bar x\in P_{original} \}$$
and shown how to transform feasible solutions of the original and aggregated LPs into each other. Note that $\sparsifier(\aggregator(\bar x))$ is not necessarily equal to $\bar x$.

We want to go one step further and also show how to transform every dual solution of the aggregated LP into a dual solution of the original LP and vice versa, without changing the objective value. This helps to compute lower bounds on the fractional biclique partition number. The proof will be done in the next section.

\subsection{Dual}
In this section, we provide two linear maps $\DualSparsifier: \mathcal D_{aggr}\to \mathcal D_{original}$ and $\DualAggregator: \mathcal D_{original}\to \mathcal D_{aggr}$, which preserve the objective value of the dual. It directly follows that 
$$\max \{\mathds{1}^T y :\> M^T y \le \mathds{1} \}=\max \{\mathds{1}^T \bar y :\> \bar M^T \bar y \le \mathds{1}\}.$$

\begin{definition}[Dual Aggregator]
    Let $G^{\otimes k}=(V,E)$ be a bipartite graph. The dual aggregator is the linear map $\DualAggregator: \mathcal D_{original}\to \mathcal D_{aggr}$,
    $$
    \DualAggregator(\bar y) := \sum_{e\in E} \ones_{[e]} \bar y_e.
    $$
\end{definition}
Similarly to the primal aggregator, which summed up the weight of all bicliques with the same condensed formula, the dual aggregator sums up the weight of all edges that are in the same orbit.

To help with proving the properties of the dual aggregator, we state two useful lemmas.

\begin{lemma}\label{LemmaOccurences}
    Let $e$, $B$ be fixed. Then $$\frac {|\langle B\rangle|}{|[e]|}oc([e],B) = \sum_{B'\in \langle B\rangle} \bar M_{e,B'}.$$
\end{lemma}
\begin{proof}    
    \begin{align*}
        &\frac{|\langle B \rangle|}{|[e]|} oc([e],B)\\
        &=\frac{|\langle B \rangle|}{|[e]|} \sum_{e'\in [e]}\bar M_{e',B} &\text{def. }oc(\cdot)\\
        &=\sum_{[B']\subseteq\langle B\rangle}\frac{|[B']|}{|[e]|} \sum_{e'\in [e]}\bar M_{e',B'} &\langle\cdot\rangle\text{ is a disj. union of orbits}\\
        &=\sum_{[B']\subseteq\langle B\rangle}\frac{|[B']|}{|A(G^{\otimes k})|}\sum_{g\in A(G^{\otimes k})}\bar M_{g\cdot e,B'} &\text{orbit-stabilizer thm.}\\
        &=\sum_{[B']\subseteq\langle B\rangle}\frac{|[B']|}{|A(G^{\otimes k})|}\sum_{g\in A(G^{\otimes k})}\bar M_{e,g^{-1}\cdot B'} &\text{existence of inverse}\\
        &=\sum_{[B']\subseteq\langle B\rangle}\frac{|[B']||A(G^{\otimes k})|}{|A(G^{\otimes k})||[B']|}\sum_{B''\in[B']}\bar M_{e,B''} &\text{orbit-stabilizer thm.}\\
    &=\sum_{B'\in\langle B\rangle}\bar M_{e,B'}.&\langle\cdot\rangle\text{ is a disj. union of orbits}\\
    \end{align*}
\end{proof}
Now we show that the image of $\DualAggregator$ is indeed a subset of $\mathcal D_{aggr}$. After that, we prove that it also satisfies the property that $\ones^T y=\ones^T\bar y$.

\begin{theorem}
    Let $\bar M^T\bar y\le \ones$. Then $ M^T\DualAggregator(\bar y)\le \ones$ and $\ones^T\bar y=\ones^T\DualAggregator(\bar y)$.
\end{theorem}
\begin{proof}
 Let $y:= \DualAggregator(\bar y)$. Let $B$ be fixed. $ M^T\DualAggregator(\bar y)\le \ones$ holds as

\begin{align*}
    |\langle B\rangle|
    &\ge \sum_{B'\in\langle B\rangle} (\bar M_{B'})^T\bar y &\bar M^T\bar y\le \ones\\
    &=\sum_{B'\in\langle B\rangle }\sum_{[e]\in [E]}\sum_{e'\in [e]}\bar M_{e',B'}\bar y_{e'}&\text{matrix multiplication} \\
    &=\sum_{[e]\in [E]}\sum_{e'\in [e]}\bar y_{e'} \frac {|\langle B\rangle|}{|[e]|}oc({[e],B}) &\text{\Cref{LemmaOccurences}} \\
    &={|\langle B\rangle|}\sum_{[e]\in [E]} M_{[e],\langle B\rangle}y_{[e]}.
    &\text{def. }y \text{ and }M\\
\end{align*}
Thus,
$$
1\ge \sum_{[e]\in [E]} M_{[e],\langle B\rangle}y_{[e]}.
$$
So, $M^T\DualAggregator(\bar y)\le 1$. $\ones^T\bar y = \ones^T\DualAggregator(\bar y)$, as
$$
\mathds 1^T \bar y=\sum_{[e']\in {[E]}}  \sum_{e\in {[e']}} \bar y_e = \sum_{[e]\in [E]}y_{[e]}=\mathds 1^Ty.
$$
\end{proof}
Thus we know that $$\max \{\mathds{1}^T y :\> M^T y \le \mathds{1} \}\ge\max \{\mathds{1}^T \bar y :\> \bar M^T \bar y \le \mathds{1}\},$$
as every original solution has an equivalent aggregated solution with the same objective value.

Next, we define a linear map $\DualSparsifier$ that transforms some $y\in \mathcal D_{aggr}$ to some $\bar y\in \mathcal D_{original}$. 

\begin{definition}[Dual Sparsifier]
    Let $G^{\otimes k}=(V,E)$ be a bipartite graph. The dual sparsifier is the map $\DualSparsifier:\mathcal D_{aggr}\to \mathcal D_{original}$,
    $$
    \DualSparsifier(y) := \sum_{e\in E} \ones_{e} \frac {y_{[e]}}{|[e]|}.
    $$
\end{definition}

Similar to the primal sparsifier, which distributes the weight assigned to a condensed formula evenly over all bicliques with that condensed formula, the dual sparsifier distributes the weight assigned to every edge orbit evenly over all edges in that orbit.

First, we prove that the image of the linear map is indeed in $\mathcal D_{original}$. After that, we prove that it preserves the objective value, so $\ones^T y=\ones^T\bar y$.

\begin{theorem}
    Let $M^Ty\le \ones$. Then $\bar M^T\DualSparsifier(y)\le \ones$ and $\ones^T y = \ones^T\DualSparsifier(y)$.
\end{theorem}
\begin{proof}
Let $B=(V_B,E_B)$ be fixed. Define $\bar y := \DualSparsifier(y)$.
\begin{align*}
    1 \ge (M_{\langle B\rangle})^Ty 
    &=\sum_{[e]\in[E]}M_{[e],\langle B\rangle}y_{[e]} &\text{matrix multiplication}\\
    &= \sum_{[e]\in[E]} oc({[e],B}) \frac {y_{[e]}} {|[e]|} &\text{def. }M\\
    &= \sum_{e\in E_B} \frac {y_{[e]}} {|[e]|} &\text{def. }oc(\cdot)\\
    &= \sum_{e\in E_B} \bar y_e &\text{def. }\bar y\\
    &= \sum_{[e']\in {[E]}}\sum_{e\in[e']} \bar M_{e,B}\bar y_e. &\bar M_{e,B}=0 \iff e\not \in B
\end{align*}
So, $\bar M^T \DualSparsifier(y)\le 1$.
$\ones^Ty=\ones^T\DualSparsifier(y)$, as
$$\mathds 1^Ty = \sum_{[e]\in {[E]}}y_{[e]}=\sum_{[e]\in {[E]}}\frac {|[e]|}{|[e]|}y_{[e]}=\sum_{[e']\in {[E]}}\sum_{e\in [e']}\bar y_e=\sum_{e\in E}\bar y_e=\mathds 1^T\bar y.$$
\end{proof}

Combining both theorems, we have proven that $$\max \{\mathds{1}^T y :\> M^T y \le \mathds{1} \}=\max \{\mathds{1}^T \bar y :\> \bar M^T \bar y \le \mathds{1}\}.$$

\section{The Automorphism Group of \texorpdfstring{$D^{\otimes k}$}{Dᵏ}}
\label{theAutomorphismGroupOfD}
We categorize the automorphisms of $Aut(D^{\otimes k})$ into three subgroups: mirroring ($A_{mir}(D^{\otimes k})$), permutation of Kronecker factors ($A_{perm}(D^{\otimes k})$), and transposing ($A_{transp}(D^{\otimes k})$), which we define below. In \Cref{Aut(D)IsProduct} we prove that the product of the three groups is indeed $Aut(D^{\otimes k})$.

The three subgroups of $Aut(D^{\otimes k})$ are:
\begin{enumerate}
    \item (Mirroring) For every Kronecker factor, we can mirror it or leave it as is by multiplying it by 
    $$
    J =
    \begin{pmatrix}
        0 & 0 & 1 \\
        0 & 1 & 0 \\
        1 & 0 & 0
    \end{pmatrix} \text{ or }
    I_3 = 
    \begin{pmatrix}
        1 & 0 & 0 \\
        0 & 1 & 0 \\
        0 & 0 & 1
    \end{pmatrix},
    $$
    as $J\cdot D\cdot J^T=D$. We can mirror a single Kronecker factor by using a property of Kronecker products: For any $3\times3$ matrices $C_1,...,C_k,C'_1,...,C'_k$, it holds that $(C_1\otimes ...\otimes C_k)(C'_1\otimes ...\otimes C'_k)=C_1C'_1\otimes...\otimes C_kC'_k$ \cite{KroneckerBuch}.
     Let $P_i=I_3^{\otimes (i-1)}\otimes J\otimes I_3^{\otimes (k-i)}$ for some $i$. Then $P_iD^{\otimes k}P_i^T$ mirrors the $i$-th Kronecker factor and $P_iD^{\otimes k}P_i^T=D^{\otimes k}$. There are $2^k$ possible ways to mirror $D^{\otimes k}$ (including no mirroring at all). Mirroring is isomorphic to $(\mathds Z_2)^k$. We call this subgroup $A_{mir}(D^{\otimes k})$.
    \item (Permutation of Kronecker Factors) We can permute the Kronecker factors of any graph $G^{\otimes k}$.
    There always exists a permutation matrix $P$ such that for arbitrary $n \times n$-matrices $C$ and $C'$, we have $C \otimes C' = P(C' \otimes C)P^T$ \cite{KroneckerPermuation}. Choosing $C = C' = G$, we obtain $P(G \otimes G)P^T = G \otimes G$. This can be extended to obtain every permutation of the Kronecker factors, once again using the law given above (this time for more general dimensions) \cite{KroneckerBuch}. Thus, we can use $I_i\otimes P\otimes I_{j}$ for some $i,j$ to swap any two neighboring Kronecker factors. By repeated application, we can generate any permutation of Kronecker factors of $G^{\otimes k}$. As this works for any graph, it also works for Kronecker powers of the Domino graph. Permutation of Kronecker factors is isomorphic to the symmetric group $S_k$ and has $k!$ elements. We call this subgroup $A_{perm}(D^{\otimes k})$.
    \item (Transpose) For completeness, we also mention that there is a third subgroup of $Aut(D^{\otimes k})$, which we will not use for practical reasons. It holds that $D^T=D$. This property can be lifted to the $k$-th Kronecker power, as $(D^{\otimes k})^T=(D^{\otimes(k-1)})^T\otimes D^T$ \cite{KroneckerBuch}. So we know that $D^{\otimes k}=(D^{\otimes k})^T$. For every dimension there exists a so-called commutation matrix $K$ satisfying $K\cdot vec(C)=vec((C)^T)$ for any matrix $C$ \cite{10.1214/aos/1176344621}. For $C=D^{\otimes k}$, $K\in Aut(D^{\otimes k})$. Thus, $\{K,I_{3^{k}\cdot3^{k}}\}$ is a subgroup of $Aut(D^{\otimes k})$ that is isomorphic to $\mathds Z_2$. We call this subgroup $A_{transp}(D^{\otimes k})$. As this subgroup only doubles the number of automorphisms and generates some edge cases, we decided not to use this subgroup.
\end{enumerate}
Note that all three automorphism subgroups contain, except for the identity automorphism, disjoint automorphisms: $A_{mir}(D^{\otimes k})$ changes entries in the tuple representation from 0 to 2 and vice versa as well as from 3 to 5 and vice versa, maintaining that left nodes stay left nodes and right nodes stay right nodes. $A_{transp}(D^{\otimes k})$ changes entries in the tuple representation replacing all 0s with 3s, all 1s with 4s and all 2s with 5s or vice versa, changing a left node to a right node or a right node to a left node. $A_{perm}(D^{\otimes k})$ permutes tuple entries without changing entries. Thus, they are all different automorphisms.

The automorphism subgroup that we use in our program is $A(D^{\otimes k})\subseteq Aut(D^{\otimes k})$ with $A(D^{\otimes k})\cong (\mathds Z_2)^k\rtimes S_k$. 

Note that mirroring and then applying a permutation can yield a different automorphism compared to permuting and then mirroring. However, it is possible to generate every automorphism in $A(D^{\otimes k})$ by first using mirroring and then permuting the Kronecker factors: consider some automorphisms $g_l\in A_{mir}(D^{\otimes k})$ and $h_{i,j}\in A_{perm}(D^{\otimes k})$ where $g_l$ mirrors the $l$-th coordinate and $h_{i,j}$ swaps coordinate $i$ with coordinate $j$. When $i\neq l\neq j$, then $g_l\circ h_{i,j}=h_{i,j}\circ g_{l}$, as they change disjoint coordinates. When $i=l$, then the automorphism $g_i\circ h_{i,j}$ is equivalent to the automorphism $h_{i,j}\circ g_j$, where $g_j\in A_{mir}(D^{\otimes k})$ mirrors the $j$-th coordinate. Thus, every automorphism $h_{i,j}\circ g_l$ can be represented by an automorphism $g_{l'}\circ h_{i,j}$. 

The fact that it is possible to generate every automorphism in $A(D^{\otimes k})$ by first using mirroring and then permuting the Kronecker factors with $A_{mir}(D^{\otimes k})\cap A_{perm}(D^{\otimes k})=\{id\}$ is one characterization of the semidirect product ($\rtimes$). 

$A_{transp}(D^{\otimes k})$ commutes with every element of $ A_{mir}(D^{\otimes k})\rtimes A_{perm}(D^{\otimes k})$. For this reason we can use a direct product with $A_{transp}(D^{\otimes k})$ to obtain $Aut(D^{\otimes k})$ from $A(D^{\otimes k})$.

$A(D^{\otimes k})$ has a size of $|A_{perm}(D^{\otimes k})|\cdot |A_{mir}(D^{\otimes k})|=k!\cdot 2^k$.

We will use $A(D^{\otimes k})$ as the underlying group for all orbit calculations that follow. The transposing symmetry is left out, as it generates many edge cases and only halves the number of node orbits.

Regarding $A(D)$ there are four node orbits of $D$: $L^1_0:=\{0,2\}, L^1_1:=\{1\}, R^1_0:=\{3,5\}, R_1^1:=\{4\}$. 
In addition, $D$ has four edge orbits $$a:= \{\{0,5\},\{2,3\}\}, b:=\{\{1,3\},\{1,5\}\},c:=\{\{1,4\}\},d:=\{\{0,4\},\{2,4\}\}.$$

To construct the node orbits of $D^{\otimes k}$ we want to use that all nodes can be written as a $k$-tuple of nodes in $D$. For every permutation of a tuple, the corresponding node is in the same orbit as the non-permuted node because of Kronecker permutation. This statement will be proven in the next lemma. \Cref{orbitProduct} is the formal notation for calculating node orbits from node orbits of smaller Kronecker powers.

\begin{definition}[Orbit Product]\label{orbitProduct}
    Let $D^{\otimes (k+k')}=(V,E)$ be the $(k+k')$-th Kronecker power of the Domino graph. The orbit product $L^k_i\circledast L^{k'}_{i'}$ of two node orbits $L^k_i$ of $D^{\otimes k}$ and $L^{k'}_{i'}$ of $D^{\otimes k'}$ is the set 
    $$
    L^k_i\circledast L^{k'}_{i'}
    :=S_{k+k'}\cdot\{(x_{1},...,x_{k},x'_{1},...,x'_{k'})\in V:(x_1,...,x_k)\in L_i^k, (x'_{1},...,x'_{k'})\in L^{k'}_{i'}\}.
    $$
    The orbit product $R^k_i\circledast R^{k'}_{i'}$ of two node orbits $R^k_i$ and $R^{k'}_{i'}$ is the set 
    $$
    R^k_i\circledast R^{k'}_{i'}
    :=S_{k+k'}\cdot\{(x_{1},...,x_{k},x'_{1},...,x'_{k'})\in V:(x_1,...,x_k)\in R_i^k, (x'_{1},...,x'_{k'})\in R^{k'}_{i'}\}.
    $$
\end{definition}

\begin{lemma}\label{lemma:numerNodesPerOrbit}
    $D^{\otimes k}=(V,E)$ has $2k+2$ node orbits $L_0^k,...,L_{k}^k,R_0^k,...,R_k^k$ regarding $A(D^{\otimes k})$, where 
    $$ L_i^k=(L_0^1)^{\circledast (k-i)}\circledast (L_1^1)^{\circledast i},$$
    $$R_i^k=(R_0^1)^{\circledast (k-i)}\circledast (R_1^1)^{\circledast i}$$

    with $0\le i\le k$.

    The sizes of the orbits are $|L_i^k|={\binom k i}\cdot {2^{k-i}}$ and $|R_i^k|={\binom k i}\cdot {2^{k-i}}$, respectively.
\end{lemma}
\begin{proof}
    First, notice that $L_i^k$ and $R_i^k$ are very symmetric. For most of the proof, we will consider nodes in $L_i^k$. The proof for $R_i^k$ follows symmetrically from the same argument.
    We prove that $L_0^k,...,L_{k}^k,R_0^k,...,R_k^k$ are node orbits in three steps. First, we show that $L_0^k,...,L_{k}^k,R_0^k,...,R_k^k$ partition $V$. Second, we show that for any node $x\in L_i^k$, no group action changes the orbit of $x$, so $g\cdot x\in L_i^k$. Lastly, we show that for any two nodes $x,y\in L_i^k$, there is an automorphism $g\in A(D^{\otimes k})$ with $g\cdot x=y$.
    After proving that $L_0^k,...,L_{k}^k,R_0^k,...,R_k^k$ are node orbits, we calculate the size of each orbit.
    
     By the definition of $L_i^k$ and $R_i^k$ we see that these sets form a partition of $V$: Every left node $x$ of $D^{\otimes k}$ can be written as a tuple $(x_1,...,x_k)$. $L_i^k$ contains all nodes that have $i$ components in $L_1^1$ and $k-i$ components in $L_0^1$. In previous chapters we have already shown for $D$ that $L_0^1,L_1^1,R_0^1$ and $R_1^1$ are node orbits and partition all nodes. Therefore, every $x_j$ is in exactly one of $L_0^1$ and $L_1^1$, as node orbits partition nodes. Thus, $x$ is in exactly one set $L_i^k$.
    
    It remains to show that every node $(x_1,...,x_k)\in L_i^k$ can be transformed into every other node $(y_1,...,y_k)\in L_i^k$ and no other nodes in $V\setminus L_i^k$ by group actions.
    
    Consider any left node $(x_1,...,x_k)\in L_i^k$. We show that mirroring any one coordinate or permuting Kronecker factors does not change the orbit of each node. This directly implies that also the combination of several of those actions will not change the orbit of each node.
    \begin{itemize}
        \item Applying an element of $A_{mir}(D^{\otimes k})$ that mirrors the $j$-th coordinate, we get a second node $(x_1,...,x_{j-1},y_j,x_{j+1},...,x_k)$. But we know that $y_j\in L_0^1$ exactly iff $x_j\in L_0^1$ and $y_j\in L_1^1$ exactly iff $x_j\in L_1^1$, because the automorphism group used to calculate the node orbits of $D$ contains mirroring. Then, by definition of $\circledast$, both $(x_1,...,x_{j-1},y_j,x_{j+1},...,x_k)$ and $(x_1,...,x_k)$ are in $L_i^k$.
        \item Applying swapping of Kronecker factors, we get a second node $(x_{\pi(1)},...,x_{\pi(k)})$ for some permutation $\pi$. This only reorders the tuple, so the number of components that are in $L_0^1$ and in $L_1^1$ stays the same. Then, by definition of $\circledast$, both $(x_1,...,x_k)$ and $(x_{\pi(1)},...,x_{\pi(k)})$ are in $L_i^k$.
    \end{itemize}

    Lastly, consider any left nodes $x=(x_1,...,x_k)$, $y=(y_1,...,y_k)$ that both lie in $L_i^k$. By definition of $L_i^k$, $x$ can be reordered using a permutation $\pi$ such that $x_{\pi(j)}\in L_0^1$ exactly if $y_{j}\in L_0^1$ and $x_{\pi(j)}\in L_1^1$ exactly if $y_j\in L_1^1$ for all $j$. This reordering can be imitated by applying group actions $g_1,...,g_\alpha$ swapping the Kronecker factors. Lastly, every element $x_{\pi(j)}$ of $x$ that is not already equal to $y_{j}$ gets mirrored by group actions $g'_1,...,g'_\beta$. Then we found group actions $g_1,...,g_\alpha,g'_1,...,g'_\beta$ such that for $g=g'_\beta\circ...\circ g'_1 \circ g_\alpha\circ ...\circ g_1$, $g\cdot x=y$. 

    To show that $|L_i^k|={\binom k i}\cdot {2^{k-i}}$, we first notice that we need to compute all permutations of $i$ ones and $k-i$ zeros (i).
    We notice that for every node $(x_1,...,x_k)$, $x_j\in \{0,1,2\}$ for all $j$. Further, we have $k-i$ indices $j$ for which $x_j\in\{0,2\}=L_0^1$ and $i$ indices $j$ for which $x_j\in \{1\}= L_1^1$. Thus, at every position where $x_j\in L_0^1$, we have two possible values (ii).
    Then we see that there are $$\underbrace{\binom k i}_{\text{(i)}}\cdot\underbrace{2^{k-i}}_{\text{(ii)}}$$ many nodes in orbit $L_i^k$.
\end{proof}

To prove that $(A_{mir}(D^{\otimes k})\rtimes A_{perm}(D^{\otimes k}))\times A_{transp}(D^{\otimes k})=Aut(D^{\otimes k})$, we will first show some properties of $D^{\otimes k}$ and use them to derive the main result. The main property we show is that certain nodes have unique sets of neighbors.
Let $G=(V,E)$ be a graph. For any node $v\in V$, its \textit{neighbors} $\mathcal N(v)$ are defined as the set of nodes $\mathcal N(v):=\{u:\{u,v\}\in E\}$.
Let $S\subseteq V$ be a set of nodes. Then $\mathcal N(v,S):=\{u\in S:\{u,v\}\in E\}$ is the set of neighbors of $v$ that lie in $S$.

If two nodes $u,v$ do not have the same number of neighbors, no automorphism $g$ can map $u$ to $v$. The number of neighbors of a node is called its \textit{degree}.

\begin{lemma} \label{degree}
    All nodes $u\in L_i^k\cup R_i^k$ of $D^{\otimes k}$ have the same degree of $\deg(u)=2^{k-i}3^i$.
\end{lemma}
\begin{proof}
    Every node $u\in L_i^k\cup R_i^k$ of $D^{\otimes k}$ can be represented as a tuple $u=(u_1,...,u_k)$, where each entry corresponds to one node of $D$. As $u\in L_i^k\cup R_i^k$, it has $k-i$ entries in $L_0^1\dot\cup R_0^1$ and $i$ entries in $L_1^1\dot\cup R_1^1$. There is an edge connecting $u$ to node $v=(v_1,...,v_k)$ if there is an edge $\{u_j,v_j\}$ in $D$ for every $j$. For every $u_j$ that is in $L_0^1\dot\cup R_0^1$, there are two edges in $D$. For every $u_j$ that is in $L_1^1\dot \cup R_1^1$, there are three edges in $D$.
    Thus, there are $2^{k-i}\cdot 3^{i}$ edges for nodes $u\in L_i^k\cup R_i^k$.
\end{proof}

When we know that some node $u$ has a unique set of neighbors $\mathcal N(u)$ and an automorphism specifies where each neighboring node is mapped, then there is only one position where $u$ can be mapped by the automorphism. The next lemma proves that every left node has a unique set of neighbors in $R_0^k$. Thus, when we know where $R_0^k$ is mapped by an automorphism, the positions of all left nodes can be derived from this.

\begin{lemma}\label{uniqueNeighborInR0}
    Every left node in $D^{\otimes k}$ has a unique set of neighbors in $R_0^k$.
\end{lemma}
\begin{proof}
We prove the claim by induction on $k$.

In $D$, we can check that every left node has a unique set of right neighbors in $R_0^1$: $\mathcal N(0,R_0^1)=\{5\}$, $\mathcal N(1,R_0^1)=\{3,5\}$ and $\mathcal N(2,R_0^1)=\{3\}$.

Suppose every left node $u=(u_1,...,u_{k-1})$ in $D^{\otimes(k-1)}$ has a unique set of neighbors $\mathcal N(u,R_0^{k-1})\subseteq R_0^{k-1}$. 

In $D^{\otimes k}$, there are three nodes with $u$ as a prefix: 
$$(u,0):=(u_1,...,u_{k-1},0), (u,1):=(u_1,...,u_{k-1},1), \text{ and } (u,2):=(u_1,...,u_{k-1},2).$$ By definition of the Kronecker product, they have three different sets of neighbors in $R_0^k$:
\begin{align*}
&\mathcal N({(u,0)},R_0^{k})=\{(v_1,...,v_{k-1},5)\mid (v_1,...,v_{k-1})\in \mathcal N(u,R_0^{k-1})\},\\ 
&\mathcal N({(u,1)},R_0^{k})=\{(v_1,...,v_{k-1},v_k)\mid (v_1,...,v_{k-1})\in \mathcal N(u,R_0^{k-1}),v_k\in\{3,5\}\}, \text{and} \\
&\mathcal N({(u,2)},R_0^{k})=\{(v_1,...,v_{k-1},3)\mid (v_1,...,v_{k-1})\in \mathcal N(u,R_0^{k-1})\},
\end{align*}
which are pairwise different. Note that $\mathcal N({(u,0)},R_0^{k})$ and $\mathcal N({(u,2)},R_0^{k})$ are even disjoint. By the induction hypothesis, no other nodes share the set of neighbors $\mathcal N(u,R_0^{k-1})$ of $u$, as all other nodes start with a different prefix. So any other node must have a different set of neighbors than $(u,0),(u,1)$ and $(u,2)$.
\end{proof}

\begin{corollary}\label{uniqueNeighborInL0}
    Every right node in $D^{\otimes k}$ has a unique set of neighbors in $L_0^k$.
\end{corollary}
\begin{proof}
    Follows from \Cref{uniqueNeighborInR0} by symmetry.
\end{proof}

Note that we use orbit sets, which are based on $A(D^{\otimes k})$, and not sets that are based on the full $Aut(D^{\otimes k})$. We want to show something about $Aut(D^{\otimes k})$, so this may seem like a wrong starting point. However, they are just used as arbitrary sets, and we do not use the fact that they have some properties regarding automorphisms. All statements that we show in \Cref{uniqueNeighborInR0} to \Cref{uniqueNeighborsOfL0} concern only neighbourhoods of sets of nodes, which happen to also be in one orbit of $A(D^{\otimes k})$.

\begin{corollary}\label{disjointNeighbors}
    Let \begin{align*}
u&=(u_1,...,u_{i-1},0,u_{i+1},...,u_k),\\
u'&=(u_1,...,u_{i-1},2,u_{i+1},...,u_k)
\end{align*}
be left nodes of $D^{\otimes k}$, which differ in coordinate $i$. Then $\mathcal N(u,R_0^k)$ and $\mathcal N(u',R_0^k)$ are disjoint.
Similarly, let 
\begin{align*}
v&=(v_1,...,v_{i-1},3,v_{i+1},...,v_k),\\
v'&=(v_1,...,v_{i-1},5,v_{i+1},...,v_k)
\end{align*}
be right nodes of $D^{\otimes k}$ that differ in coordinate $i$. Then $\mathcal N(v,L_0^k)$ and $\mathcal N(v',L_0^k)$ are disjoint.
\end{corollary}
\begin{proof}
    Follows directly from the constructed sets in \Cref{uniqueNeighborInR0}.
\end{proof}

In the previous lemmas and corollary, we have reduced the number of nodes that we need to determine an automorphism to the set of ${\binom k 0}\cdot2^{k-0}= 2^k$ nodes in $R_0^k$. We will now further lower the number of nodes that need to be considered to $2k$ nodes. We do this by showing that every node in $R_0^k$ has a unique set of neighbors in $L_{k-1}^k$. $L_{k-1}^k$ has $\binom k {k-1}\cdot 2^{k-(k-1)}=k\cdot2$ nodes. Thus, when we know where an automorphism maps the nodes of $L_{k-1}^k$, then we know where the nodes of $R^{k}_0$ are mapped. And when we know where they are mapped, all other nodes follow directly from the previous lemmas.

For the next proofs, it is helpful to remember that all nodes in $L_{k-1}^k$ have $k-1$ coordinates with entry $1$ and only one coordinate with entry $0$ or $2$. Similarly, nodes in $R_{k-1}^k$ have $k-1$ coordinates with entry $4$ and only one coordinate with entry $3$ or $5$.

\begin{lemma}\label{uniqueNeighborsOfR0}
    Every right node in $R_0^k$ has a unique set of neighbors in $L_{k-1}^k$. 
\end{lemma}
\begin{proof}
We prove the claim by induction on $k$.

Let $k=1$. In $D$, we can check that every node in $R_0^k=R_0^1$ has a unique set of left neighbors in $L_{k-1}^k=L_0^1$: $\mathcal N(5,L_0^1)=\{0\}$ and $\mathcal N(3,L_0^1)=\{2\}$. This is also proven in \Cref{uniqueNeighborInL0}.

Suppose every node $u=(u_1,...,u_{k-1})\in R^{k-1}_{0}$ has a unique set of neighbors $\mathcal N(u,L_{k-2}^{k-1})\subseteq L_{k-2}^{k-1}$. 

In $D^{\otimes k}$, there are two nodes in $R_0^k$ with $u$ as a prefix: $(u,3):=(u_1,...,u_{k-1},3)$ and $(u,5):=(u_1,...,u_{k-1},5)$. By the definition of the Kronecker product, they have two different sets of neighbors in $L_{k-1}^k$: 
\begin{align*}
&\mathcal N({(u,3)},L_{k-1}^k)=\{(v_1,...,v_{k-1},1)\mid (v_1,...,v_{k-1})\in \mathcal N(u,L_{k-2}^{k-1})\}\cup \{(1,...,1,2)\},\\
&\mathcal N((u,5),L_{k-1}^k)=\{(v_1,...,v_{k-1},1)\mid (v_1,...,v_{k-1})\in \mathcal N(u,L_{k-2}^{k-1})\}\cup \{(1,...,1,0)\}. 
\end{align*}
As no other node shares the prefix $u$, no other node can use $\mathcal N(u,L_{k-2}^{k-1})$ in the construction of its set of neighbors. Thus, all other nodes must have different sets of neighbors.
\end{proof}

\begin{corollary}\label{uniqueNeighborsOfL0}
    Every left node in $L_0^k$ has a unique set of neighbors in $R_{k-1}^k$.
\end{corollary}
\begin{proof}
    Follows directly from \Cref{uniqueNeighborsOfR0} by symmetry.
\end{proof}

We now reduce the set of nodes needed to determine each automorphism one last time. For this we find unique pairs of nodes in $L_{k-1}^k$ (and symmetrically in $R_{k-1}^k$) such that when the image of one node of the pair is specified by an automorphism, the image of the other node of the pair is uniquely determined. When we know where one node of the pair is mapped, then the other one follows. In this way, we obtain a set of $k$ nodes which is a subset of $L_{k-1}^k$ which uniquely determines each automorphism.

\begin{lemma}\label{uniquePairsInLk-1}
    Let $u,u' \in L_{k-1}^k$, $v,v'\in L_{k-1}^k\cup R_{k-1}^k$ with
    \begin{align*}
        &&u=(u_1,...,u_{{\color{red}i}-1},0,u_{{\color{red}i}+1},...,u_k),
        &u'=(u_1,...,u_{{\color{red}i}-1},2,u_{{\color{red}i}+1},...,u_k), \\
        &&v=(v_1,...,v_{{\color{red}j}-1},x,v_{{\color{red}j}+1},...,v_k),
        &v'=(v_1,...,v_{{\color{red}j}-1},x+2,v_{{\color{red}j}+1},...,v_k), \\
        &&x&\in\{0,3\}.
    \end{align*}
    Let $g\in Aut(D^{\otimes k})$.
    Then, $g\cdot u=v$ implies $g\cdot u'=v'$.
    $g\cdot u=v'$ implies $g\cdot u'=v$.
\end{lemma}
\begin{proof}
Let $u=(u_1,...,u_{i-1},0,u_{i+1},...,u_k),
    u'=(u_1,...,u_{i-1},2,u_{i+1},...,u_k)\in L_{k-1}^k$ be fixed.

Suppose $g$ is an automorphism with $g\cdot u=v$ for $v\in L_{k-1}^k\cup R_{k-1}^k$ as defined above. Suppose $v\in L_{k-1}^k$. Seyed
Morteza Mirafzal has proven that every automorphism on a connected bipartite graph either maps all left nodes to left nodes or all left nodes to right nodes \cite{mirafzal2020automorphism}. Every left node of $D^{\otimes k}$ is connected to $(4,...,4)$. Every right node of $D^{\otimes k}$ is connected to $(1,...,1)$. $(4,...,4)$ and $(1,...,1)$ are therefore also connected. So the bipartite graph $D^{\otimes k}$ is connected and we can apply this result. So $g\cdot u'\in L_{k-1}^k$, as $g\cdot u'$ must have the same number of neighbors as $u'$ and $L_{k-1}^k $ contains exactly those left nodes that have the same number of neighbors as $u'$, as proven in \Cref{degree}. Every node in $L_{k-1}^k$ has $2^{k-1}$ neighbors in $R^k_{0}$. $u$ and $u'$ do not share any neighbors in $R^{k}_{0}$, which is proven in \Cref{disjointNeighbors}. As $2\cdot2^{k-1}=2^k=|R^k_0|$, there is no node other than $v'$ with $2^{k-1}$ neighbors in $R^k_0$ that are all different from the neighbors of $v$. Thus, $g\cdot u'=v'$. By symmetry, the same holds for $v\in R_{k-1}^k$.
\end{proof}

\begin{corollary}\label{uniquePairsInRk-1}
     Let $u,u'\in R_{k-1}^k$, $v,v'\in L_{k-1}^k\cup R_{k-1}^k$ with
    \begin{align*}
        &&u=(u_1,...,u_{{\color{red}i}-1},3,u_{{\color{red}i}+1},...,u_k),
        u'&=(u_1,...,u_{{\color{red}i}-1},5,u_{{\color{red}i}+1},...,u_k),\\
        &&v=(v_1,...,v_{{\color{red}j}-1},x,v_{{\color{red}j}+1},...,v_k),
        v'&=(v_1,...,v_{{\color{red}j}-1},x+2,v_{{\color{red}j}+1},...,v_k), \\
        &&x&\in\{0,3\}.
    \end{align*}
    Let $g\in Aut(D^{\otimes k})$.
    Then, $g\cdot u=v$ implies $g\cdot u'=v'$.
    $g\cdot u=v'$ implies $g\cdot u'=v$.
\end{corollary}
\begin{proof}
    Follows from \Cref{uniquePairsInLk-1} by symmetry.
\end{proof}

Using all properties shown above, we can now show that every automorphism is uniquely determined by a special set of $k$ nodes. 

\begin{theorem}
    Every automorphism of $D^{\otimes k}$ is uniquely determined by its actions on the node set $L^k_{aut}:=\{(v_1,...,v_{i-1},0,v_{i+1}...,v_k): 1\le i\le k,~ v_j=1 ~for ~all~ j\neq i \}\subseteq L_{k-1}^k$.
\end{theorem}
\begin{proof}
By the definition of automorphism, any automorphism $g$ can only map node $v$ to node $u$ if $v$ and $u$ have the same number of neighbors.

Therefore, $D^{\otimes k}$ has at least $k+1$ orbits: Note that these are exactly the sets $V_i^k=R_i^k\cup L_i^k$ for all $0\le i\le k$, as shown in \Cref{degree}.
We will show that every automorphism is uniquely determined by its actions on $L^k_{aut}$.

It is enough to show that any automorphism $g$ with $g\cdot v=v$ for all $v\in L^k_{aut}$ is the identity automorphism to prove that any automorphism can be uniquely determined by its actions on $L^k_{aut}$: 
Assume that $g\cdot v=v$ for all $v\in L^k_{aut}$ implies that $g$ is the identity automorphism. Consider some automorphisms $h,h'$ for which $h(v)=h'(v)$ for all $v\in L^k_{aut}$. Then $h^{-1}(h'(v))=v$ for all $v\in L^k_{aut}$. Thus, $h^{-1}\circ h'=id$ by assumption. But then $h'=h$. So it is enough to show that an automorphism $g$ with $g\cdot v=v$ for all $v\in L^k_{aut}$ is the identity automorphism.

Suppose $g$ is the automorphism that maps every $v\in L^k_{aut}$ to itself, so $g\cdot v=v$.
We again use Seyed Morteza Mirafzal's result that every automorphism on a connected bipartite graph either maps all left nodes to left nodes or all left nodes to right nodes \cite{mirafzal2020automorphism}. We can again use it because $D^{\otimes k}$ is bipartite and connected.
Thus, $g$ must map all left nodes to left nodes and all right nodes to right nodes.

By \Cref{uniquePairsInLk-1}, which states that $L^k_{aut}$ uniquely determines where all other nodes in $L_{k-1}^k$ have to be mapped, we then know that for every node $v\in L_{k-1}^k$, $g\cdot v=v$. By \Cref{uniqueNeighborsOfR0}, which states that every node in $R_0^k$ has a unique set of neighbors, we know that for every node $v\in R_0^k$, $g\cdot v=v$. By \Cref{uniqueNeighborInR0}, which states that every left node has a unique set of neighbors in $R_0^k$, we know that for every left node $l$, $g\cdot l=l$. This includes also all left nodes in $L_0^k$. By \Cref{uniqueNeighborInL0}, which states that every right node has a unique set of neighbors in $L_0^k$, we then know that also for every right node $r$, $g\cdot r=r$. Then we know for all nodes $v$ that $g\cdot v=v$, so $g$ must be the identity automorphism.

Thus, $L^k_{aut}$ uniquely determines every automorphism.
\end{proof}

\begin{corollary} \label{Aut(D)IsProduct}
    $Aut(D^{\otimes k})$ is isomorphic to $((\mathbb Z_2)^k\rtimes S_k)\times \mathbb Z_2$.
\end{corollary}
\begin{proof}
We will count all possible automorphisms and arrive at the desired $((\mathbb Z_2)^k\rtimes S_k)\times \mathbb Z_2$.

Consider all nodes that are in $L_{k-1}^k$. By \Cref{lemma:numerNodesPerOrbit} $L_{k-1}^k$ contains $|L_{k-1}^{k}|=k\cdot 2$ nodes. Thus, $L^k_{aut}$ contains $k$ nodes.

There are $4k$ nodes in $V_{k-1}^k=L_{k-1}^k\cup R_{k-1}^k$, to which $g$ can map the first node in $L^k_{aut}$. By \Cref{uniquePairsInLk-1} this fixes where the counterpart of the first left node is mapped and whether all left nodes are mapped to left nodes or all left nodes are mapped to right nodes \cite{mirafzal2020automorphism}. So there are $2(k-1)$ ways to assign the second left node, $2(k-2)$ possibilities for the third node and so on.
Thus, we arrive at the formula

$$
4k\cdot  \prod_{i=1}^{k-1} 2(k-i)=2^k\cdot k!\cdot 2. 
$$
The described actions are isomorphic to the group $((\mathbb Z_2)^k\rtimes S_k)\times \mathbb Z_2$: 
Choosing whether left nodes are mapped to left nodes or left nodes are mapped to right nodes is equivalent to $\mathbb Z_2$ and $A_{transp}(D^{\otimes k})$.
Afterwards, choosing for every node pair onto which node pair it is mapped is equivalent to $S_k$ and $A_{perm}(D^{\otimes k})$.
Now we know for every pair of nodes onto which two nodes it is mapped. Deciding which node of the pair is mapped onto which of the two nodes for every pair is equivalent to $\mathbb Z_2^{k}$ and $A_{mir}(D^{\otimes k})$. $2^k\cdot k!\cdot 2$ is an upper bound on the size of the automorphism group. The group $(A_{mir}(D^{\otimes k})\rtimes A_{perm}(D^{\otimes k}))\times A_{transp}(D^{\otimes k})$, which is equivalent to $((\mathbb Z_2)^k\rtimes S_k)\times \mathbb Z_2$, contains this number of automorphisms. The reason the semidirect product is needed is explained in the beginning of this chapter. Thus, we are done.
\end{proof}

We can directly derive the edge orbits of $D^{\otimes k}=(V,E)$ from the node orbits.

Consider an edge $e=\{(u_1,...,u_k),(v_1,...,v_k)\}\in E$. As it is an edge of a bipartite graph, it always connects a left node with a right node. For easier readability, we will write it as a $2\times k$ matrix 
$$e= \begin{pmatrix}
    u_1&...&u_k\\v_1&...&v_k
\end{pmatrix},$$ 
where the left node is always in the top row and the right node is always in the bottom row.
We can simplify the notation of the matrix by replacing $3$ with $2$, $4$ with $1$ and $5$ with $0$, as the bottom row only uses numbers in the range $[3,5]$ and the top row only uses numbers in the range $[0,2]$.

For an edge $e'\in [e]$ there must be a group action $g=g_1\circ...\circ g_\alpha$ such that every group action $g_i$ is either permuting the Kronecker factors or mirroring a Kronecker factor and $\{g\cdot (u_1,...,u_k),g\cdot(v_1,...,v_k)\}=e'$ for some $\alpha$.
Permutation of Kronecker factors changes the order of the columns of the matrix. Mirroring of a Kronecker factor changes every $0$ entry to a $2$ entry and vice versa. Notice that, using the simplified notation, the edges $\begin{pmatrix}
    0\\0
\end{pmatrix}$ and $\begin{pmatrix}
    2\\2
\end{pmatrix}$ exist, while $\begin{pmatrix}
    0\\2
\end{pmatrix}$ and $\begin{pmatrix}
    2\\0
\end{pmatrix}$ do not, by definition of the Domino graph. Thus, there is an $e$ with $e'\in [e]$ which has every $\begin{pmatrix}
    2\\2
\end{pmatrix}$ vector replaced by a $\begin{pmatrix}
    0\\0
\end{pmatrix}$ vector.
More specifically, there is an $e$ with $e'\in[e]$ that only uses 4 kinds of column vectors, which we call:

$$a= \begin{pmatrix}0\\0\end{pmatrix},b= \begin{pmatrix}1\\0\end{pmatrix},d= \begin{pmatrix}0\\1\end{pmatrix} \text{ and } c= \begin{pmatrix}1\\1\end{pmatrix},$$
using $b$ and $d$ for the vectors with one 1, as both behave very similarly and $b$ and $d$ look alike.

Sorting the vectors (by swapping Kronecker factors), we obtain one representation for each orbit: $a^ib^j c^{\ell}d^{h}$ with $i+\ell+h+j=k$.\footnote{This nice way to write representatives was initially found by entering the sizes of edge orbits of $Aut(D^{\otimes k})$ for small $k$: \url{https://oeis.org/A002623}}

From this we can derive the following formula to count the number of edge orbits, using a variant of the Gaussian sum\footnote{The number of orbits for $k=1,...,6$ is 4, 10, 20, 35, 56, 84.}:
\begin{align*}
&\underbrace{\sum_{i=0}^k}_{\#\text{possible } a}
\underbrace{\sum_{j=0}^{k-i}}_{\#\text{possible } b}
\underbrace{\sum_{\ell=0}^{k-i-j}}_{\#\text{possible }c}
\underbrace{1}_{\# \text{possible }d}\\
&=\sum_{i=0}^k \sum_{j=0}^{k-i} k-i-j+1\\
&=\sum_{i=0}^k k(k-i+1)-i(k-i+1)- (\sum_{j=0}^{k-i}j) +1(k-i+1)\\
&=\sum_{i=0}^k (k-i)(k-i+1)- \frac{(k-i)(k-i+1)}2 +k-i+1\\
&=\sum_{i=0}^k \frac{k^2-2ik+k+i^2-i}2 +k-i+1\\
&=\sum_{i=0}^k \frac{k^2-2ik+3k+i^2-3i+2}2\\
&=\frac 1 6 (k^3 + 6 k^2 + 11 k + 6)\\
&= \Theta(k^3).
\end{align*}

We call the edge orbits $a^i b^j c^{\ell}d^h$, with $i+j+\ell+h=k$. The name represents the set of edges which can be transformed by group actions to the representative edge $a^ib^jc^\ell d^h$.

\section{Maximal Bicliques}
\label{MaximalBicliquesSection}
To find all subbicliques of a bipartite graph in practice, it can be helpful to look at its maximal bicliques.
Let $G=(V_G,E_G)$ be a bipartite graph and $B=(V_B,E_B)$ be a biclique of $G$. $B$ is a \textit{maximal biclique} if, for all nodes $v\in V_G\setminus V_B$, there is no edge set $E'_{G}\subseteq E_G$ such that $B'=(V_B\cup\{v\},E'_{G})$ is a biclique of $G$.

Intuitively, maximal bicliques are all bicliques that cannot be extended by another node.
\begin{lemma}\label{subOfMax}
    Every biclique is a subbiclique of a maximal biclique.
\end{lemma}
\begin{proof}
    Consider any biclique $B_i=(V_i,E_i)$. If $B_i$ is maximal, then we are done. So assume $B_i$ is not maximal. Then there is a node $n_{i+1}$ and an edge set $E_{i+1}$ such that $B_{i+1}:= (V_i\cup\{n_{i+1}\},E_{i+1})$ is a biclique. Either $B_{i+1}$ is maximal, or we can repeat the procedure at most $|V|$ times until $B_{i+j}$ is maximal for some $j$. But then $B_i$ is a subbiclique of $B_{i+j}$ and we are done.
\end{proof}
\begin{lemma}\label{LemmaMaxBicliques}
    There are $4^k$ maximal bicliques of $D^{\otimes k}$.
\end{lemma}
\begin{proof}
Watts proves in Lemma 6.14 of her thesis \cite{Watts2001BicliqueCovers} as well as in Lemma 5.2 (1) of a peer-reviewed paper \cite{watts2006fractional} that for every two bipartite graphs $G=(L\dot\cup R,E),H=(L'\dot \cup R',E')$, each biclique of $G\otimes H$ (in her paper $G\tilde \times H$, but it is defined the same way as the Kronecker product in this thesis) is a subgraph of a product biclique of $G\otimes H$. A product biclique of $G\otimes H$ is a biclique of $G\otimes H$ that can be written as $B_G\otimes B_H$, where $B_G$ is a biclique of $G$ and $B_H$ is a biclique of $H$. 

Consider the $4$ maximal bicliques of $D$.
\begin{align*}
&&B_1^{max}=\begin{pmatrix}
    \cdot & 1 & 1 \\
    \cdot & 1 & 1 \\
    \cdot & \cdot &\cdot
\end{pmatrix},
&B_2^{max}=\begin{pmatrix}
    \cdot & \cdot &\cdot\\
    1 & 1 & \cdot \\
    1 & 1 & \cdot
\end{pmatrix},\\
&&B_3^{max}=\begin{pmatrix}
    \cdot & \cdot &\cdot\\
    1 & 1 & 1 \\
    \cdot & \cdot &\cdot\\
\end{pmatrix},
&B_4^{max}=\begin{pmatrix}
    \cdot & 1 &\cdot\\
    \cdot & 1 & \cdot \\
    \cdot & 1 & \cdot 
\end{pmatrix}.    
\end{align*}
There are $4^k$ product bicliques $B$ of the form $B=B_{x_1}^{max}\otimes ...\otimes B_{x_k}^{max}$ with $x_i\in \{1,...,4\}$.

In addition, we see that any biclique $B$ that can be represented as a Kronecker product containing biclique $B_5\not\in\{B_1^{max},...,B_4^{max}\}$ of $D$ as a factor is not a maximal biclique: By \Cref{subOfMax}, either $B_5\subset B_1^{max}$, $B_5\subset B_2^{max}$, $B_5\subset B_3^{max}$, or $B_5\subset B_4^{max}$. Thus, we can add some rows or columns to $B_5$ so that $B$ remains a biclique. So $B$ cannot be maximal.

Thus, there are at most $4^k$ maximal bicliques, as only product bicliques can be maximal by repeated application of the lemma by Watts and every product matrix is either a product of maximal bicliques of $D$ or is a subgraph of a product of maximal bicliques. 

There are also at least $4^k$ maximal bicliques: There are no bicliques $B:=B_{x_1}^{max}\otimes ...\otimes B_{x_k}^{max}$ and $B':=B_{x'_1}^{max}\otimes ...\otimes B_{x'_k}^{max}\neq B$ of $D^{\otimes k}$ such that $B$ is a subgraph of $B'$. Let $i$ be the first index at which $B$ and $B'$ have different factors $x_i$ and $x'_i$. As $B_{x_i}^{max}$ and $B_{x'_i}^{max}$ are maximal, they are not subgraphs of each other. But then $B$ is not a subgraph of $B'$ by definition of Kronecker products. Thus, every biclique that is a product of maximal bicliques must be maximal.
\end{proof}

As we can take the Kronecker product of bicliques, it makes sense to also define the Kronecker product of condensed formula classes.

\begin{definition}[Kronecker Product]
    Let $\langle B\rangle,\langle B'\rangle$ be two condensed formula classes of $D^{\otimes k}$. The Kronecker product $\langle B\rangle\otimes \langle B'\rangle$ is $\langle B\otimes B'\rangle$.
\end{definition}
\begin{lemma}\label{OrbitKroneckerPower}
Let $B, B'$ be bicliques with $\langle B\rangle = \langle B'\rangle$ of $D^{\otimes m}$, and $C,C'$ be bicliques with $\langle C\rangle =\langle C'\rangle$ of $D^{\otimes n}$. Then it holds that
$\langle B\rangle \otimes \langle C\rangle = \langle B'\rangle \otimes \langle C\rangle
=\langle B\rangle \otimes \langle C'\rangle = \langle B'\rangle \otimes \langle C'\rangle$.
\end{lemma}

\begin{proof}
By the definition of the Kronecker product for condensed formula classes, we need to prove that $\langle B\otimes C\rangle = \langle B' \otimes C\rangle=\langle B\otimes C'\rangle = \langle B' \otimes C'\rangle$. It is enough to prove that $\langle B\otimes C\rangle = \langle B' \otimes C\rangle$ for any bicliques $B,B'$ and $C$. Swapping of Kronecker powers in combination with applying the lemma multiple times yields the other results.

Let $B,B'$ be bicliques of $D^{\otimes m}$ and $C$ be a biclique of $D^{\otimes n}$. 
Let $f$ be a bijective function, mapping every edge of $B$ onto an edge of $B'$ in the same edge orbit. As the function is bijective, every edge of $B'$ then also has a unique edge in $B$ that is mapped to the edge. This function must exist, as $\langle B \rangle = \langle B'\rangle$ and thus the number of edges that lie in each edge orbit is the same. Consider any pair of edges $e:=\{(u_1,...,u_m),(v_1,...,v_m)\},e':=f(e)=\{(u'_1,...,u'_m),(v'_1,...,v'_m)\}$. Then for every edge $e''=\{(u''_1,...,u''_n),(v''_1,...,v''_n)\}$ of $C$, the edges $$\{(u_1,...,u_m,u''_1,...,u''_n),(v_1,...,v_m,v''_1,...,v''_n)\}$$ and $$\{(u'_1,...,u'_m,u''_1,...,u''_n),(v'_1,...,v'_m,v''_1,...,v''_n)\}$$ lie in the same orbit, as edge orbits are computed coordinate-wise, the first $m$ entries lie in the same orbit and the second $n$ entries are identical.

Thus, for every edge orbit, $B\otimes C$ and $B' \otimes C$ have the same number of edges in that orbit. Thus $\langle B\otimes C\rangle = \langle B' \otimes C\rangle$.

As both Kronecker products coincide in the number of edges of every edge orbit, they must be in the same condensed formula class, by definition of a condensed formula class.
\end{proof}
Thus, we can use the Kronecker product of condensed formula classes of $D$ without specifying the bicliques of the condensed formula class (as we do in \Cref{CondensedMaxBicliques}). 
Note that this proof requires that the automorphism group acts coordinate-wise and includes swapping of the Kronecker factors. This proof does not work for all subgroups of automorphism groups and all bipartite graphs.
\begin{lemma}\label{CondensedMaxBicliques}
    There are $\Theta (k^2)$ different condensed formula classes of maximal bicliques of $D^{\otimes k}$. Each has the form $\langle a,b,c,d\rangle^{\otimes h}\otimes\langle2b,c\rangle^{\otimes i}\otimes \langle c,2d\rangle^{\otimes j}$ for some $h,i,j$ with $h+i+j=k$ and contains only one orbit of a maximal biclique.
\end{lemma}
\begin{proof}
There are $4^k$ many maximal bicliques of the Domino graph, by \Cref{LemmaMaxBicliques}. The lemma also shows that every maximal biclique can be written as a product of maximal bicliques of $D$. By \Cref{OrbitKroneckerPower}, the condensed formula class of any maximal biclique is 
$\langle a,b,c,d\rangle^{\otimes h}\otimes\langle2b,c\rangle^{\otimes i}\otimes \langle c,2d\rangle^{\otimes j}$ with $h+i+j=k$. There are $\sum_{h=0}^k\sum_{i=0}^{k-h}1 =\frac 1 2 (k+1)(k+2) = \frac 1 2 (k^2+3k+2)=\Theta(k^2)$ different condensed formula classes, as for every $h+i+j=k$ the condensed formulas are pairwise different.

In the following, we prove that every condensed formula class of this form only contains one orbit of a maximal biclique, and that the sum over the orbit sizes of maximal bicliques is exactly the number of maximal bicliques of $D^{\otimes k}$.

First, we compute the orbit size of one biclique orbit per condensed formula class. For this we compute the stabilizer of one biclique of each orbit and use the orbit-stabilizer theorem \cite{orbitStabilizerTheorem} in combination with Lagrange's theorem. Afterwards we show that there are no maximal bicliques left which could be in other orbits.

We first compute the stabilizers of
\begin{align*}
&&B_1^{max}=\begin{pmatrix}
    \cdot & 1 & 1 \\
    \cdot & 1 & 1 \\
    \cdot & \cdot &\cdot
\end{pmatrix},
&B_2^{max}=\begin{pmatrix}
    \cdot & \cdot &\cdot\\
    1 & 1 & \cdot \\
    1 & 1 & \cdot
\end{pmatrix},\\
&&B_3^{max}=\begin{pmatrix}
    \cdot & \cdot &\cdot\\
    1 & 1 & 1 \\
    \cdot & \cdot &\cdot\\
\end{pmatrix},
&B_4^{max}=\begin{pmatrix}
    \cdot & 1 &\cdot\\
    \cdot & 1 & \cdot \\
    \cdot & 1 & \cdot 
\end{pmatrix}.    
\end{align*}
Afterwards we extend our argument for $D^{\otimes k}$.

First, we analyse how mirroring acts on $B_i^{max}$ for $i\in\{1,..,4\}$. Let $$J=\begin{pmatrix}
    0 & 0 & 1\\ 0 & 1 & 0\\ 1 & 0 & 0
\end{pmatrix}.$$ For $B_i^{max}\in\langle a,b,c,d\rangle$: $I B_i^{max}I^T=B_i^{max}$, $JB_i^{max}J^T\neq B_i^{max}$. For $B_i^{max}\in\langle 2b,c\rangle\cup\langle c,2d\rangle$: $I B_i^{max}I^T=JB_i^{max}J^T=B_i^{max}$. Thus, we can multiply each $B_3^{max}$ and $B_4^{max}$ factor either by $J$ or $I$.

For $D^{\otimes k}$ we also need to consider the permutation of Kronecker factors. We only need the stabilizer of one biclique per biclique orbit to know the size of the orbit. So it is enough to only consider the concrete bicliques $(B_1^{max})^{\otimes h}\otimes(B_3^{max})^{\otimes i}\otimes (B_4^{max})^{\otimes j}\in \langle a,b,c,d\rangle^{\otimes h}\otimes\langle2b,c\rangle^{\otimes i}\otimes \langle c,2d\rangle^{\otimes j}$ to analyse one biclique orbit per condensed formula class. We know we can swap each $B_1^{max}$ factor with any other $B_1^{max}$ factor. The same is true for factors of $B_3^{max}$ and $B_4^{max}$. Thus, $h!i!j!$ of the $k!$ many possible permutations of Kronecker factors belong to the stabilizers of $(B_1^{max})^{\otimes h}\otimes(B_3^{max})^{\otimes i}\otimes (B_4^{max})^{\otimes j}$ with $h+i+j=k$.
So in general, $(B_1^{max})^{\otimes h}\otimes(B_3^{max})^{\otimes i}\otimes (B_4^{max})^{\otimes j}\in \langle a,b,c,d\rangle^{\otimes h}\otimes\langle2b,c\rangle^{\otimes i}\otimes \langle c,2d\rangle^{\otimes j}$ has $h!i!j!\cdot2^{i+j}$ elements in its stabilizer.

A reminder, as we need the size of the automorphism group for the orbit-stabilizer theorem: $A(D^{\otimes k})$ has $2^k\cdot k!$ elements. 

When we count the number of maximal bicliques that lie in one of the described biclique orbits by using the orbit-stabilizer theorem, we get
\begin{align*}
    \sum_{x=(B_1^{max})^{\otimes h}\otimes(B_3^{max})^{\otimes i}\otimes (B_4^{max})^{\otimes j}} |[x]| =&\sum_{h=0}^{k}\sum_{i=0}^{k-h} \frac{2^k\cdot k!}{h!i!(k-h-i)!\cdot2^{i+(k-h-i)}}\\
    =&2^k\cdot k!\cdot\sum_{h=0}^{k} \frac{1}{2^{k-h}h!}\cdot\sum_{i=0}^{k-h} \frac{1}{i!(k-h-i)!}\\
    =&4^k.
\end{align*}

Thus, every condensed formula class of this form contains exactly one biclique orbit that corresponds to a maximal biclique, as the number of bicliques counted equals the number of maximal bicliques in $D^{\otimes k}$. 
\end{proof}

\section{Omitted Lemmas and Proofs for Lower Bounds}\label{sec:lower bound proofs}

\begin{lemma}\label{lem:factor}
For $k \ge 0$, it holds for the compressed node orbit counts $\ell,r$ of any biclique of $D^{\otimes k}$ that
\[
S_k(\ell,r)^5 \le \Gamma^{k} \cdot T_k(\ell)^4 \cdot T_k(r)^4,
\]
where 
\[
    \Gamma := \max \left\{\frac{1 + (1+\gamma^4)^5}{(1+\gamma^5)^4} : \gamma \ge 0\right\} \le 2.113397.
\]
\end{lemma}

\begin{proof}
We prove the statement by induction on $k$. The assertion is immediate for $k=0$. Empty node sets also give a trivial inequality. Assume the assertion holds for $k-1$.

Consider a fixed biclique $B$. For each actual node of the first Kronecker factor, define for \begin{align*}
    L^{[i]}_B &:= \{u': (i, u') \in L_B\} & i &\in \{0,1,2\} \text{, and} \\
    R^{[j]}_B &:= \{v': (j, v') \in R_B\} & j &\in \{3,4,5\} .
\end{align*}    
Let $\ell^{[i]}$, $r^{[j]}$ denote their compressed suffix counts, i.e.,
\begin{align*}
    \ell_0 &= \ell^{[0]} + \ell^[2], & \ell_1 &= \ell^{[1]} \text{, and} \\
    r_0 &= r^{[3]} + r^{[5]}, & r_1 &= r^{[4]}.
\end{align*}
Whenever both slices are nonempty, $i$ and $j$ form an edge of $D$, and $L^{[i]}_B \times R^{[j]}_B$ is a biclique of $D^{\otimes (k-1)}$. Thus, the induction hypothesis applies to its counts. Put
\begin{align*}
    w_v &= \begin{cases} 1 & \text{for }v \in V_0 \\ x^4 & \text{for }v \in V_1 \end{cases} \text{,} &
    K &= \begin{pmatrix}
        1 & 1 & 1 \\
        1 & 0 & 1 \\
        1 & 1 & 1
    \end{pmatrix}\label{eq:K}
\end{align*}
Observe that for any $i \in \{0,1\}$ and $v \in V_i$, we have $w_v = x^{4i}$. Splitting the sum by the actual first nodes gives
\begin{equation}
    S_k(\ell,r) = \sum_{i,j} K_{ij} w_i w_j S_{k-1}(\ell^{[i]},r^{[j]}).\label{eq:recursion}
\end{equation}
Terms corresponding to nonedges of $D$ vanish because the corresponding two slices cannot both be nonempty. Define
\begin{align*}
\alpha_i &:= w_i T_{k-1}(\ell^{[i]})^{4/5}, & \beta_j &:= w_j T_{k-1}(r^{[j]})^{4/5}.
\end{align*}
Applying the induction hypothesis to \eqref{eq:recursion} yields
\begin{equation}
    S_k(\ell,r) \le \Gamma^{(k-1)/5} \sum_{i,j} K_{ij} \alpha_i \beta_j.\label{eq:bound after IH}
\end{equation}
The supports of $\alpha,\beta$ form a biclique of $D$. We claim
\begin{equation}
    \sum_{i,j} K_{ij} \alpha_i \beta_j \le \Gamma^{1/5} \cdot \left(\sum_i \alpha_i^{5/4}\right)^{4/5} \cdot \left(\sum_j \beta_j^{5/4}\right)^{4/5}.\label{eq:claim}
\end{equation}
To prove \eqref{eq:claim} contain these supports in one of the four maximal bicliques of $D$. On either square biclique, relabel its two row and two column coordinates locally to the top left of $K$, i.e., the indices will be in \{0,1\} matching theier node orbits. Then, Hölder's inequality gives
\begin{align*}
    [(\alpha_0 + \alpha_1)\cdot\beta_0 + \alpha_0 \cdot \beta_1] &\le [(\alpha_0 + \alpha_1)^5 + \alpha_0^5]^{1/5} \cdot (\beta_0^{5/4} + \beta_1^{5/4})^{4/5} \\
    &\le \Gamma^{1/5} \cdot [\alpha_0^{5/4} + \alpha_1^{5/4}]^{4/5} \cdot (\beta_0^{5/4} + \beta_1^{5/4})^{4/5}
\end{align*}
because $\Gamma$ captures the worst case over all non-negative choices for $\alpha_{0,1}$: For $\alpha_0 = 0$, the ratio is $1$. For $\alpha_0 > 0$ substitute $\alpha_1 = \gamma^4 \cdot \alpha_0$ for some $\gamma \ge 0$. Cancelling $\alpha_0$ yields
\[
\frac{1 + \left(1+\gamma^4\right)^5}{\left(1+\gamma^5\right)^4},
\]
which we want to upper bound by $\Gamma$.
We can obtain a numerical value for $\Gamma$ s.t.~$0 < 2.113397 -\Gamma < 10^{-6}$ from Lemma~\ref{lem:Gamma}.
For either star biclique, Hölder's inequality gives the smaller fifth-power constant $2 \le \Gamma$. This proves \eqref{eq:claim}.

Finally, linearity of $T_{k-1}$ and its recursion imply
\begin{align*}
    \sum_{i} \alpha_i^{5/4} &= T_{k-1}(\ell^{[0]}) + x^5 T_{k-1}(\ell^{[1]}) + T_{k-1}(\ell^{[2]}) = T_{k-1}(\ell_0) + x^5 T_{k-1}(\ell_1) = T_k(\ell), \\
    \sum_{j} \beta_j^{5/4} &= T_k(r) \text{, similarly.}
\end{align*}
Combining \eqref{eq:bound after IH} and \eqref{eq:claim}, we obtain
\[
S_k(\ell,r) \le \Gamma^{k/5} \cdot T_k(\ell)^{4/5} \cdot T_k(r)^{4/5}.
\]
Taking fifth powers proves the assertion.
\end{proof}

\begin{lemma}\label{lem:Gamma}
\begin{align*}
\Gamma :=& \max\left\{\frac{1 + (1+\gamma^4)^5}{(1+\gamma^5)^4}: \gamma \ge 0 \right\} = \frac{855\hat{\gamma}^2+1531\hat{\gamma}+1170}{1331},
\end{align*}
where
\[
\gamma^*=\frac{\sqrt[3]{\frac{25+3\sqrt{69}}{2}}+\sqrt[3]{\frac{25-3\sqrt{69}}{2}}-1}{3}.
\]
attains the maximum.
\end{lemma}

\begin{proof}
Define
\[
f(\gamma) := \frac{1 + \left(1+\gamma^4\right)^5}{\left(1+\gamma^5\right)^4} \qquad\text{with}\qquad f'(\gamma) = -\frac{20 \gamma^3}{(1+\gamma^5)^5} \cdot \underbrace{\left[\gamma - (1-\gamma)\cdot\left(1+\gamma^4\right)^4\right]}_{=:p(\gamma)}.
\]
Since $f(\gamma)$ is bounded for $\gamma \ge 0$, the maximum is attained at the boundary or at a root of the first derivative. At the boundary, we have $f(0)=2$ and $\lim_{\gamma\to\infty} f(\gamma) = 1$. For $\gamma > 0$, the factor before the bracket in the derivative is negative; thus, any other root must be determined by the polynomial $p(\gamma)$ in the bracket, which can be written as
\begin{align*}
\gamma-(1-\gamma)(1+\gamma^4)^4 =\frac{\gamma^3+\gamma^2-1}{2} \cdot \Big[ &
\gamma^6(1-\gamma)^2(1+\gamma^2)^2 + 2\gamma^4(1-\gamma)^2(1+\gamma^4)^2\\
+&\big((1-\gamma)(1-\gamma^3)-\gamma^6\big)^2 + (1-\gamma-\gamma^5)^2
\Big],
\end{align*}
where the bracket is a sum of squares, thus, nonnegative and even positive because the first term is only 0 at $\gamma=0$ or $\gamma=1$, whereas the last one is 1 at these points. Hence, any root is determined by $\gamma^3 + \gamma^2 - 1$, which has it extrema at $\gamma=-2/3$ and $\gamma = 0$. For $\gamma > 0$ it is strictly increasing with values from $-1$ to $\infty$, hence, it must have a root $\hat{\gamma} > 0$. One can verify that this is indeed $\hat{\gamma}$ from the statement of the Lemma. To determin $\Gamma$, we can repeatedly substitute $\hat{\gamma}^3 = 1 - \hat{\gamma}^2$ in $f(\hat{\gamma})$ until one obtains the quadratic expression from the statement of the Lemma.
\end{proof}
\end{document}